\documentclass{jfm}
\usepackage{amsmath,mathtools}
\usepackage{stmaryrd}
\usepackage{hyperref}
\usepackage[mathlines]{lineno}
\usepackage[position=top]{subcaption}

\makeatletter
\let\DOTSI\relax 
\newcommand*{\Uint}{%
  \DOTSI
  \mathop{%
    \mathpalette\@LetterOnInt{\smile}%
  }%
  \mkern-\thinmuskip 
  \int
}
\newcommand*{\Xint}{%
  \DOTSI
  \mathop{%
    \mathpalette\@LetterOnInt{\times}%
  }%
  \mkern-\thinmuskip 
  \int
}
\newcommand*{\@LetterOnInt}[2]{%
  \sbox0{$#1\int\m@th$}%
  \sbox2{$%
    \ifx#1\displaystyle
      \textstyle
    \else
      \scriptscriptstyle
    \fi
    #2%
  \m@th$}%
  \dimen@=.4\dimexpr\ht0+\dp0\relax
  \ifdim\dimexpr\ht2+\dp2\relax>\dimen@
    \sbox2{\resizebox*{!}{\dimen@}{\unhcopy2}}%
  \fi
  \dimen@=\wd0 %
  \ifdim\wd2>\dimen@
    \dimen@=\wd2 %
  \fi
  \rlap{\hbox to \dimen@{\hfil
    $#1\vcenter{\copy2}\m@th$%
  \hfil}}%
  \ifdim\dimen@>\wd0 %
    \kern.5\dimexpr\dimen@-\wd0\relax
  \fi
}
\makeatother

\usepackage{soul}
\usepackage[dvipsnames]{xcolor}
\newcommand{\change}[1]{#1}
\newenvironment{changeenv}{}{}
\renewcommand{\st}[1]{}

\setstcolor{red}

\newcommand{\e}{\mathrm{e}}

\newcommand{\upd}{\mathrm{d}}
\renewcommand{\upi}{\mathrm{i}}
\renewcommand{\Re}{\mathrm{Re}}

\newcommand{\R}{\mathbb{R}}

\newcommand{\w}{\mathrm{w}}

\newcommand{\vo}{\mathrm{v}}
\newcommand{\mean}[1]{\langle#1\rangle}
\newcommand{\jump}[1]{\llbracket#1\rrbracket}

\shorttitle{Wilks et al.}
\shortauthor{B. Wilks, Z. J. Wegert, M. H. Meylan, V. J. Challis \& N. Thamwattana}

\title{Water wave scattering by a submerged \st{rectangular} anisotropic elastic plate}

\author{Ben Wilks\aff{1,2}\corresp{\email{b.wilks@adelaide.edu.au}}, Zachary J. Wegert\aff{3}, Michael H. Meylan\aff{2}, Vivien J. Challis\aff{3} \and Ngamta Thamwattana\aff{2}}

\affiliation{\aff{1} School of Mathematical Sciences, Adelaide University, Mawson Lakes SA 5095, Australia
\aff{2} School of Computer and Information Sciences, University of Newcastle, Callaghan NSW 2308, Australia
\aff{3}School of Mathematical Sciences, Queensland University of Technology, Brisbane QLD 4001, Australia}

\begin{document}
\maketitle

\begin{abstract}
The problem of three-dimensional linear water wave scattering by a submerged, rectangular and horizontal anisotropic elastic plate is considered. The problem is solved using a dry modes expansion, in which the component diffraction and radiation problems are reduced to hypersingular integral equations and solved numerically using a constant panel method. \change{The modes and frequencies of vibration are found using either a Rayleigh--Ritz method or the finite element method implemented in Gridap.} The boundary integral equation aspect of the method is validated against an eigenfunction matching code for a submerged rigid elastic disc. Benchmark calculations for submerged \change{square} \change{isotropic and} anisotropic elastic plates are presented\change{, for clamped, simply supported and free edge boundary conditions. Example calculations for arbitrary shaped plates with mixed boundary conditions, including multiple plates, are also presented to showcase the method.}
\end{abstract}


\section{Introduction}

\change{The interaction of water waves with floating elastic plates has been extensively studied over many decades, motivated by applications ranging from ice–wave interaction to offshore engineering structures; foundational papers in two and three dimensions using Green function method are \citet{NEWMAN199447} in two dimensions and \citet{meylan2002wave} in three-dimensions. In contrast, the corresponding problem of submerged elastic plates remains significantly less developed despite its growing relevance in emerging wave-energy technologies, particularly concepts involving piezoelectric or deformable submerged structures for energy conversion \citep{behera2015hydroelastic,renzi2016hydroelectromechanical,zheng2023water,ding2025nonlinear}.} 

\change{The solution for submerged rigid plates has received significant study. The two-dimensional scattering problem for a rigid plate was solved by  \citet{parsons1992scattering} using a hypersingular integral equation for the jump in velocity potential across the plate. Water wave scattering by a submerged circular rigid plate was solved using eigenfunction matching by \citet{yu1993analysis} in the case that the plate is fixed, and by \citet{MARTIN_FARINA_1997, FARINA1998121} using a boundary integral equation and expansion-collocation approach in the case that the plate is allowed to move in heave. The submerged elliptic rigid plate was solved by \citet{zhang1996wave} using eigenfunction matching. Integral-transform methods for submerged horizontal plates were developed by \citet{porter2015linearised}.}

\change{The extension to submerged elastic plates was considered by \citet{meylan2009water} using an eigenfunction expansion. For a semi-infinite submerged elastic plate, \citet{williams_meylan12} obtained solutions using both the Wiener--Hopf technique and residue calculus. The semi-infinite submerged elastic plate was also studied by \citet{smith2020wiener}, who developed a Wiener--Hopf formulation for submerged elastic and poroelastic plates. A hypersingular formulation specifically for submerged elastic plates was presented by \citet{koley2020hypersingular} for obliquely incident waves in finite-depth water. \citet{zheng2020water} developed an eigenfunction-matching solution for three-dimensional wave interaction with single and multiple submerged porous elastic discs in finite-depth water and \citet{zheng2023water} solved the problem of multiple submerged circular elastic plates using a Hankel transform approach.}

\change{A modal hypersingular approach to the submerged circular elastic plate was developed by \citet{mal2024modal}. The influence of structural boundary conditions was investigated by \citet{mal2024effect}, who considered submerged circular elastic discs with free, simply supported and clamped edges. The connection between scattering, radiation and dissipation was examined by \citet{mal2025generalization}, who derived a three-dimensional energy-balance relation for a submerged poroelastic plate using Green's identity and the Kochin function. For a finite rectangular platform, \citet{desmars2018interaction} developed a three-dimensional model of a submerged flexible plate connected to discrete power take-off units. Experimental investigations of a rigid plate were considered by  \citet{geng2022wave}, who studied a fixed submerged  plate of finite thickness in a channel. The hydroelastic response of a submerged plate was investigated experimentally by \citet{polly2025experiments}, who considered a horizontal elastic plate clamped at one edge.}

\change{A key challenge in this setting is the need for computationally robust methods capable of handling plates with arbitrary geometry and complex constitutive behaviour, including anisotropic elasticity. The case of a floating anisotropic plate has only recently been solved \citep{Wilks_Meylan_Wegert_Challis_Thamwattana_2026}. Unlike classical configurations such as circular or translationally invariant geometries, which admit separable solutions or reduced modal decompositions, general submerged plates do not permit such simplifications. This lack of symmetry necessitates fully general numerical or semi-analytical approaches that can resolve coupled fluid–structure interactions without reliance on geometric separation.}

\change{We consider here the case of a submerged elastic plate assumed to be thin, which greatly simplifies our solution via the boundary element method at the cost of introducing hypersingular integral operators in the resulting equations. Our method is based on a modal expansion over the plate, which we apply to plates of arbitrary elasticity. We first consider square plates as their modes of vibration can be calculated using classical methods \cite{Young1950,LEISSA1973257}, then extend to plates of arbitrary shape using a continuous/discontinuous Galerkin finite element scheme \citep{engel_continuousdiscontinuous_2002} implemented in the \textit{Gridap} finite element ecosystem \citep{Badia2020,Verdugo2022} in the \textit{Julia} programming language. The finite element scheme is inspired by \citet{wegert2026discontinuous} who proposed a finite element formulation for submerged elastic plates in two-dimensional domains and three-dimensional channels. We show how both cases can be treated efficiently using a numerical scheme that reduces the governing system to matrix–vector operations. The resulting numerical method is robust and readily handles plates of arbitrary shape, (an)isotropy as well as multiple plates. As the aims of this paper are mainly methodological in nature, a collection of numerical results are provided in \S5, including results for square plates which we intend as benchmark calculations, as well as arbitrary shaped plates to showcase the method.}

\section{Preliminaries}
\begin{figure}
    \centering
    \includegraphics[width=\textwidth]{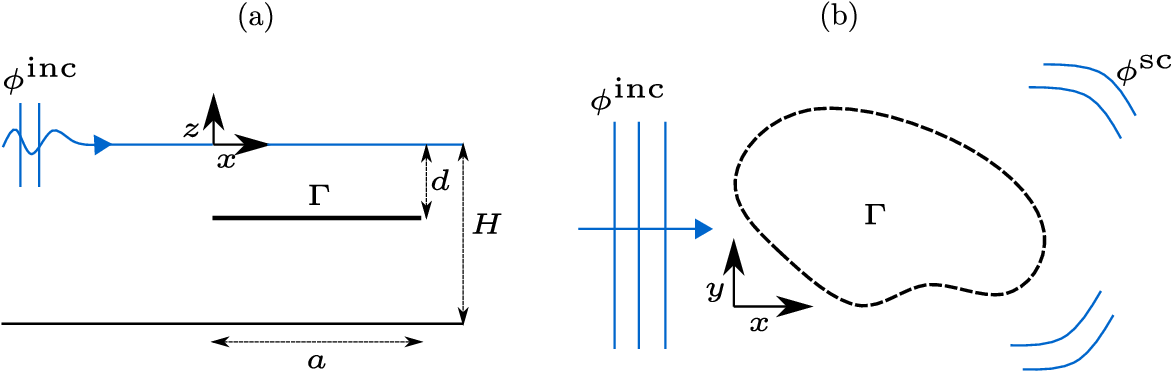}
    \caption{(a) Side and (b) plan views of the scattering problem. The plate, labelled $\Gamma$, and is at depth $d$ within a fluid of depth $H$. The dashed boundary in (b) indicates that the plate is beneath the surface. The incident wave $\phi^{\rm inc}$ excites the plate into motion, generating scattered waves $\phi^{\rm sc}$.}
    \label{fig:schematic}
\end{figure}
\change{We consider a flat horizontal plate of the form $\Gamma=\Gamma'\times\{-d\}$, where $\Gamma'\subset\mathbb{R}^2$ is bounded,} $d$ is the submergence depth of the plate \change{with $-H<-d<0$}, and that the fluid domain is $\Omega=(\R^2\times(-H,0))\setminus \Gamma$, where $H$ is the uniform equilibrium depth of the fluid. A free surface is situated at $z=0$. A schematic of the problem is given in Figure \ref{fig:schematic}. The fluid is assumed to be incompressible and inviscid, and undergoing irrotational motion. The plate is assumed to be governed by Kirchhoff--Love thin plate theory. Time-harmonic motions with time dependence $\e^{-\upi\omega t}$ are assumed. The problem becomes
\begin{subequations}\label{bvp}
\begin{align}
\Delta\phi&=0&(x,y,z)\in\Omega,\\
\partial_z\phi&=0&z=-H,\quad(x,y)\in\mathbb{R}^2,\\
\partial_z\phi&=\alpha\phi&z=0,\quad(x,y)\in\mathbb{R}^2,\\
\sqrt{r}(\partial_r-\upi k)(\phi-\phi^{\mathrm{inc}})&\to 0&\text{as }r\to\infty, \quad -H<z<0,
\end{align}
\end{subequations}
where $\alpha=\omega^2/g$, $g$ is acceleration due to gravity, $r=\sqrt{x^2+y^2}$, $k$ is the positive real solution of $k\tanh kH=\alpha$ and $\phi^{\mathrm{inc}}$ is a prescribed incident wave. Equations \eqref{bvp} are to be solved together with the kinematic and dynamic conditions \change{governing the plate's vertical displacement $\w$}, which are
\begin{subequations}
\begin{align}
    \partial_z\phi&=-\upi\omega \w&(x,y,z)\in \Gamma,\\
    \mathcal{D}\w-\omega^2\rho h\w&=-\upi\omega\rho_w\llbracket\phi\rrbracket&\change{(x,y)\in\Gamma'},\label{dynamic_submerged}
\end{align}
\end{subequations}
respectively, where $\rho_w$ is the fluid density, $\rho$ is the density of the plate and $h$ is the thickness of the plate. Note that the plate is assumed to be infinitely thin when modelling the fluid, \change{with the thickness parameter $h$ affecting the plate dynamics only via \eqref{dynamic_submerged} through the area density term $\rho h$. This assumption greatly simplifies the model at the cost of introducing hypersingular integral equations, as we shall see. Alternatively, a fluid model which resolves the thickness of the plate could be used, although we expect any effects arising to this to be minor compared to nonlinear effects.}

In \eqref{dynamic_submerged} we have also defined the jump as
\begin{equation}
\llbracket\phi\rrbracket=\phi^{\mathrm+}-\phi^{\mathrm-},\quad\text{in which}\quad\phi^{\pm}(x,y)=\lim_{z\to-d^\pm}\phi(x,y,z).
\end{equation}
Note that $\phi$ is discontinuous over the plate in general, whereas $\partial_z\phi$ is continuous, i.e., $\llbracket \partial_z\phi\rrbracket=0$. The fourth order differential operator $\mathcal{D}$ introduced in \eqref{dynamic_submerged} is given by
\begin{equation}\label{eqn: D tensor form}
    \change{\mathcal{D}=\nabla^2:(\mathbb{D}:\nabla^2),}
\end{equation}
\change{or equivalently,}
\begin{equation}\label{eqn: D expanded form}
    \mathcal{D}=D_{11\change{11}}\partial_{x}^4+4D_{1\change{112}}\partial_{x}^3\partial_{y}+2(D_{1\change{1}2\change{2}}+2D_{\change{1212}})\partial_{x}^2\partial_{y}^2+4D_{\change{2212}}\partial_{x}\partial_{y}^3+D_{22\change{22}}\partial_{y}^4,
\end{equation}
\change{for an anisotropic plate} where \change{$\mathbb{D}$ is a symmetric fourth-order tensor on $\Gamma$, with components $D_{ijkl}$, that} \st{are parameters that} describe\change{s} the rigidity of the plate\change{, $\nabla^2$ is the Hessian on $\Gamma$, and $:$ denotes double contraction}. In the special case of isotropic plates we have $D_{11\change{11}}=D_{22\change{22}}=D\coloneqq\frac{Eh^3}{12(1-\nu^2)}$ in which \change{$\nu$ is Poisson's ratio and $E$ is the Young's modulus}, $D_{1\change{1}2\change{2}}=\nu D$, $
D_{\change{12}\change{12}}=\tfrac{1}{2}(1-\nu)D$ and $D_{\change{1112}}=D_{\change{2212}}=0$. Note that \eqref{dynamic_submerged} can be written in weak form with a bilinear operator derived from the principle of least action \citep[see][for details]{Wilks_Meylan_Wegert_Challis_Thamwattana_2026}. \change{%
The results given in this paper consider various types of boundary conditions, including clamped boundary conditions
\begin{equation}\label{eqn:clamped 3d}
\left\{\begin{aligned}
    \w &= 0\\\partial_{\boldsymbol{n}}\w &= 0
\end{aligned}\right.\quad\text{on }\partial\Gamma,
\end{equation}
or simply-supported boundary conditions
\begin{equation}\label{eqn:simply-supported 3d}
\left\{\begin{aligned}
\w &= 0\\(\mathbb{D}:\nabla^2\w)\cdot\boldsymbol{n}&= 0    
\end{aligned}\right.
\quad\text{on }\partial\Gamma,
\end{equation}
or free boundary conditions
\begin{equation}\label{eqn:free 3d}
\left\{\begin{aligned}
    (\mathbb{D}:\nabla^2\w)\cdot\boldsymbol{n} &=\boldsymbol{0}\\ (\boldsymbol{\nabla}\cdot(\mathbb{D}:\nabla^2\w))\cdot\boldsymbol{n} &= 0
\end{aligned}\right.
\quad\text{on }\partial\Gamma,
\end{equation}
or a mixture of these. In the above, $\boldsymbol{n}$ denotes the outward normal to $\partial\Gamma$ and $\boldsymbol{\nabla}$ denotes the gradient on $\Gamma$.%
}

\section{Solution method}
\subsection{Dry modes expansion}\label{dry_modes_expansion_sec}
Following the dry modes expansion method of \citet{NEWMAN199447}, the unknown velocity potential $\phi$ and plate displacement $\w$ are decomposed as
\begin{equation}\label{dry_modes_expansion}
\w=\sum_{j=1}^\infty c_j \w_j,\quad\text{and}\quad
\phi=\phi^{\mathrm{di}}+\sum_{j=1}^\infty c_j\phi_j^{\mathrm{ra}},
\end{equation}
where $c_j$ are unknown coefficients and $\w_j$ are the modes of vibration of the plate, satisfying the eigenvalue problem
\begin{equation}\label{eqn: modes strong}
\mathcal{D}\w_j=\rho h\omega_j^2\w_j,
\end{equation}
in which $\omega_j$ are the associated angular frequencies of vibration. \change{For rectangular plates with identical boundary conditions on all sides, we solve the modes and frequencies of vibration using a Rayleigh--Ritz method as in \citet{Wilks_Meylan_Wegert_Challis_Thamwattana_2026} \citep[see also][]{Young1950,LEISSA1973257,Reddy_2006}. For arbitrarily shaped plates, we solve them using the finite element method, as will be described in \S\ref{sec: arb shape}} The diffraction potential $\phi^{\mathrm{di}}$ satisfies (\ref{bvp}a--d) together with the no-flow condition on the plate
\begin{align}
    \partial_z\phi^{\mathrm{di}}&=0&(x,y,z)\in\Gamma.
\end{align}
The radiation potentials $\phi_j^{\mathrm{ra}}$ satisfy (\ref{bvp}a--c) together with a modified Sommerfeld radiation condition
\begin{align}
\sqrt{r}(\partial_r-\upi k)\phi_j^{\mathrm{ra}}&\to 0&\quad\text{as }r\to\infty,\quad -H<z<0,
\end{align}
(i.e., they are purely outgoing) and the following inhomogeneous Neumann boundary condition
\begin{align}\label{radiation_mode_BC}
\partial_z \phi_j^{\mathrm{ra}}&=-\upi\omega\w_j&(x,y,z)\in\Gamma,
\end{align}
(i.e., they are each forced by the corresponding mode of vibration).

\subsection{The Green's function}\label{greens_fn_sec}
The \change{Green's} function required for our solution method satisfies
\begin{align}
    \Delta G&=\delta(x)\delta(y)\delta(z-z^\prime)&-H<z<0,\quad (x,y)\in\R^2,\\
    \partial_z G&=0&z=-H,\quad(x,y)\in\R^2,\\
    \partial_z G&=\alpha G&z=0,\quad(x,y)\in\R^2,\\
    \sqrt{r}(\partial_r-\upi k) G&\to 0 &\text{as }r\to\infty,\quad\text{for} -H<z<0.
\end{align}
It has the following representation \citep{Linton2001}
\begin{align}
-4\pi G(r,z;z^\prime) &= \frac{1}{R}+\frac{1}{\tilde{R}}+\Uint_0^\infty \frac{2(\mu+\alpha)\e^{-\mu H}}{\mu\sinh\mu H-\alpha\cosh\mu H}\nonumber\\
&\qquad\times\cosh\mu(z+H)\cosh\mu(z^\prime+H)\mathrm{J}_0(\mu r)\upd\mu,
\end{align}
where $\Uint$ denotes complex contour integration along the real line passing beneath real singularities, $\mathrm{J}_0$ is the zeroth order Bessel function of the first kind and
\begin{subequations}
\begin{align}
R = \sqrt{r^2+(z-z^\prime)^2}\quad\text{and}\quad
\tilde{R}=\sqrt{r^2+(z+z^\prime+2H)^2}.
\end{align}
\end{subequations}
We note that this representation of $G$ is not suitable for numerical computation, and that we deform the integral in the complex plane and extract the contribution from the singularity on the real axis, following the method in \cite{Wilks_Meylan_Wegert_Challis_Thamwattana_2026}.

\subsection{Diffraction problem}

We implement an abuse of notation with regards to the Green's function introduced in \eqref{greens_fn_sec}, wherein $G(\mathbf{x}^\prime,\mathbf{x})$ describes the amplitude of the Green's function at $\mathbf{x}=(x,y,z)$, given that the source point is at $\mathbf{x}^\prime=(x^\prime,y^\prime,z^\prime)$. Green's third identity is applied to the diffraction problem, in which the unknown is decomposed as the sum of the known incident wave plus the unknown scattered wave, i.e., $\phi^{\mathrm{di}}=\phi^{\mathrm{inc}}+\phi^{\mathrm{sc}}$. We obtain the representation
\begin{align}
\phi^{\mathrm{sc}}(\mathbf{x})
&=-\int_{\Gamma}\llbracket\phi^{\mathrm{sc}}(\mathbf{x^\prime})\rrbracket\partial_{z^\prime}G(\mathbf{x}^\prime,\mathbf{x}) \upd S_{\mathbf{x}^\prime},
\end{align}
where the boundary conditions for $\phi^{\mathrm{sc}}$ (inherited from those for $\phi^{\mathrm{di}}$ discussed in \textsection\ref{dry_modes_expansion_sec}) and $G$ have been applied to remove all contributions from the integral except those from the plate $\Gamma$.
 
On $\Gamma$, $\partial_z\phi^{\mathrm{sc}}=-\partial_z\phi^{\mathrm{inc}}$, thus
\begin{align}
\partial_z\phi^{\mathrm{inc}}(\mathbf{x})=\partial_z\int_\Gamma \llbracket\phi^{\mathrm{sc}}(\mathbf{x^\prime})\rrbracket\partial_{z^\prime}G(\mathbf{x}^\prime,\mathbf{x}) \upd S_{\mathbf{x}^\prime}=\Xint_\Gamma\llbracket\phi^{\mathrm{sc}}(\mathbf{x^\prime})\rrbracket\partial_z\partial_{z^\prime}G(\mathbf{x}^\prime,\mathbf{x}) \upd S_{\mathbf{x}^\prime},\label{integral_eq_submerged1}
\end{align}
where interchanging the derivative and the integral is permitted provided the resulting integral is interpreted as a Hadamard finite-part integral \citep[here denoted $\Xint$, cf.][]{FARINA1998121,KUNDU2019101912}. The Hadamard finite-part integral of an integrand $u(\mathbf{x}^\prime)/r(\mathbf{x}^\prime,\mathbf{x})^3$, in which $u(\mathbf{x}^\prime)$ is regular and $r(\mathbf{x}^\prime,\mathbf{x})$ is the Euclidean distance between $\mathbf{x}^\prime$ and $\mathbf{x}$, over a surface $S$ containing $\mathbf{x}$, is defined as \citep{MARTIN_FARINA_1997}
\begin{equation}\label{hadamard}
\Xint_S \frac{u(\mathbf{x}^\prime)}{r(\mathbf{x}^\prime,\mathbf{x})^3}\upd S_{\mathbf{x}^\prime} =\lim_{\varepsilon\to 0^+}\left\{\int_{S\setminus B_\varepsilon(\mathbf{x})}\frac{u(\mathbf{x}^\prime)}{r(\mathbf{x}^\prime,\mathbf{x})^3}\upd S_{\mathbf{x}^\prime}-\frac{2\pi u(\mathbf{x})}{\varepsilon}\right\},
\end{equation}
where $B_\varepsilon(\mathbf{x})$ is the ball of radius $\varepsilon$ centred at $\mathbf{x}$. As computed by \citet{FARINA1998121}, we have
\begin{equation}
\partial_z\partial_{z^\prime}\left.\frac{1}{R}\right|_{z=z^\prime=-d}=\frac{1}{r^3},
\end{equation}
since the plate is flat and horizontal. Then, separating the singular and regular parts of the Green's function as $-4\pi\partial_z\partial_{z^\prime}G=r^{-3}+M$, equation \eqref{integral_eq_submerged1} becomes
\begin{equation}\label{integral_equation_submerged2}
\partial_z\phi^{\mathrm{inc}}(\mathbf{x})=-\frac{1}{4\pi}\left[\Xint_\Gamma\llbracket\phi^{\mathrm{sc}}(\mathbf{x}^\prime)\rrbracket\frac{1}{r(\mathbf{x}^\prime,\mathbf{x})^3}\upd S_{\mathbf{x}^\prime} + \int_\Gamma\llbracket\phi^{\mathrm{sc}}(\mathbf{x}^\prime)\rrbracket M(\mathbf{x}^\prime,\mathbf{x})\upd S_{\mathbf{x}^\prime}\right].
\end{equation}
The boundary integral equation \eqref{integral_equation_submerged2} is solved numerically by discretising the plate  surface $\Gamma$ into a grid of \change{$N$} squares $\square_j$. Each square has dimensions $\Delta x\times\Delta x$ and midpoints $\mathbf{x}_j=(x_j,y_j,-d)$. Discretising over these squares, we obtain
\begin{equation}\label{integral_equation_submerged3}
    \partial_z\phi^{\rm inc}(\mathbf{x})\approx-\frac{1}{4\pi}\sum_{j=1}^{\change{N}}\llbracket\phi^{\mathrm{sc}}(\mathbf{x}_j)\rrbracket\left[\Xint_{\square_j}\frac{1}{r(\mathbf{x}^\prime,\mathbf{x})^3}\upd S_{\mathbf{x}^\prime} + \int_{\square_j} M(\mathbf{x}^\prime,\mathbf{x})\upd S_{\mathbf{x}^\prime}\right],
\end{equation}
where we have applied the constant panel method, which assumes $\llbracket\phi^{\mathrm{sc}}\rrbracket$ is slowly varying relative to the grid spacing, to pull it out of the integrals. A system of equations for $\llbracket\phi^{\mathrm{sc}}\rrbracket$ is finally obtained by evaluating \eqref{integral_equation_submerged3} at the grid midpoints $\mathbf{x}_i$, yielding the matrix equation $K\boldsymbol{\sigma}=\mathbf{f}$, where 
\begin{equation}\label{K_matrix}
K_{ij}=-\frac{1}{4\pi}\left[\Xint_{\square_j}\frac{1}{r(\mathbf{x}^\prime,\mathbf{x}_i)^3}\upd S_{\mathbf{x}^\prime} + \int_{\square_j} M(\mathbf{x}^\prime,\mathbf{x}_i)\upd S_{\mathbf{x}^\prime}\right],
\end{equation}
$\sigma_j=\llbracket\phi^\mathrm{sc}(\mathbf{x}_j)\rrbracket$, and $f_i=\partial_z\phi^{\mathrm{inc}}(\mathbf{x}_i)$. For numerical implementation, we approximate the elements of $K$ as
\begin{equation}\label{K_numeric}
K_{ij}=-\frac{1}{4\pi}\begin{cases}\frac{-8\sqrt{2}}{\Delta x}+\int_{\square_j}M(\mathbf{x}^\prime,\mathbf{x}_j)\upd S_{\mathrm{x}^\prime}&i=j,\\
\int_{\square_j}r(\mathbf{x}^\prime,\mathbf{x}_i)^{-3}\upd S_{\mathbf{x}^\prime}+M(\mathbf{x}_j,\mathbf{x}_i)\Delta x^2&i\neq j,\end{cases}
\end{equation}
noting (i) we have directly evaluated
    \begin{equation}
        \Xint_{\square_j}\frac{1}{r(\mathbf{x}^\prime,\mathbf{x}_j)^3}\upd S_{\mathbf{x}^\prime}=-\frac{8\sqrt{2}}{\Delta x},
    \end{equation}
    from the definition of the Hadamard finite part integral \eqref{hadamard}, (ii) the Hadamard finite part integral reduces to the usual surface integral for the off-diagonal entries, (iii) integrals appearing in \eqref{K_numeric} are evaluated numerically, and (iv) we have used the midpoint rule to evaluate
    \begin{equation}
        \int_{\square_j}M(\mathbf{x}^\prime,\mathbf{x}_i)\upd S_{\mathrm{x}^\prime}\approx M(\mathbf{x}_j,\mathbf{x}_i)\Delta x^2\quad\text{for }i\neq j.
    \end{equation}

\subsection{Radiation problems}
Given the boundary condition \eqref{radiation_mode_BC}, the radiation potentials can also be solved using the above procedure. The resulting system of equations is $K\boldsymbol{\sigma}_j=\upi\omega\mathbf{w}_j$, where $K$ is as given in \eqref{K_matrix} and
\begin{equation}
(\boldsymbol{\sigma}_j)_i=\llbracket\phi_j^{\mathrm{ra}}(\mathbf{x}_i)\rrbracket,\quad\text{and}\quad
(\mathbf{w}_j)_i=\w_j(\mathbf{x}_i).
\end{equation}

\subsection{Coupled diffraction-radiation problem}\label{coupled diffraction-radiation problem}
Finally, we couple the diffraction and radiation potentials via \eqref{dry_modes_expansion}, which requires us to solve for the unknown coefficients $c_j$. The dynamic condition \eqref{dynamic_submerged} gives
\begin{equation}
\rho h\sum_{j=1}^\infty c_j (\omega_j^2-\omega^2)\w_j+\upi\omega \rho_w\sum_{j=1}^\infty c_j\llbracket\phi_j^{\mathrm{ra}}\rrbracket=-\upi\omega\rho_{\change{w}}\llbracket\phi^{\mathrm{sc}}\rrbracket,
\end{equation}
where we have used the fact that $\llbracket\phi^{\mathrm{di}}\rrbracket=\llbracket\phi^{\mathrm{sc}}\rrbracket$. The modes of vibration of the plate $\{\w_j\}$ are an orthonormal set on $L^2(\Gamma)$ and we obtain
\begin{equation}
\rho h(\omega_m^2-\omega^2)c_m+\upi\omega\rho_w\sum_{j=1}^\infty c_j \change{\iint_{\Gamma'}}\llbracket\phi_j^{\mathrm{ra}}\rrbracket \w_m^*\upd x\,\upd y=-\upi\omega\rho_w\change{\iint_{\Gamma'}}\llbracket\phi^{\mathrm{di}}\rrbracket \w_m^*\upd x\,\upd y.
\end{equation}
The system above is truncated for numerical solution.
\subsection{\change{Extension to arbitrarily-shaped plates}}\label{sec: arb shape}
\begin{changeenv}
To solve the eigenvalue problem \eqref{eqn: modes strong} that describes the modes of vibration of arbitrarily-shaped plates, we use continuous/discontinuous Galerkin (C/DG) finite element methods \citep{engel_continuousdiscontinuous_2002} on body-fitted meshes. This allows us to avoid using $\mathcal{C}^1$ finite elements to resolve the 4$^{\rm th}$ order operator in \eqref{eqn: D tensor form}. In the following, we briefly summarise this approach.

Let us consider a triangulation $\mathcal{T}_h$, from which we construct the finite element partition $\Gamma_h$ of $\Gamma^\prime$ with characteristic mesh size $h$. Further denote $\Lambda_h$ to be the interior edges of $\Gamma_h$; $\Gamma_{{\rm cl},h}$, $\Gamma_{{\rm ss,h}}$, and $\partial\Gamma_h\setminus(\Gamma_{{\rm cl},h}\cup\Gamma_{{\rm ss},h})$ to be the clamped, simply-supported, and free boundaries, respectively; and $W_h$ to be the discrete function space
\begin{equation}
    W_h=\{v\in \mathcal{C}^0(\Gamma_h):v\vert_{K}\in \mathbb{P}_r(K)~\forall K\in\mathcal{T}_h,~v\vert_{\Gamma_{{\rm cl},h}\cup\Gamma_{{\rm ss,h}}}=0\},
\end{equation}
where $\mathbb{P}_r(K)$ denotes the set of order-$r$ Lagrange polynomials on $K$. Following the approach of \citet{engel_continuousdiscontinuous_2002}, the variational formulation for this problem is to find the eigenvalue pair $\{\omega_h,\lambda_h\}$, $\w_h\in W_h$ such that
\begin{equation}\label{eqn: variational form}
    B(\w_h,\vo_h)-\omega_h^2\int_{\Gamma_h}\rho h\w\vo~\mathrm{d}\boldsymbol{x}=0,\quad\forall\,\vo\in W_h,
\end{equation}
where
\begin{equation}
\begin{aligned}
&B(\w,\vo) = \int_\Gamma\nabla^2\vo:(\mathbb{D}:\nabla^2\w))~\mathrm{d}\boldsymbol{x} \\&~ - \int_{\Gamma_{{\rm cl},h}}((\mathbb{D}:\nabla^2\w)\cdot\boldsymbol{n})\cdot\boldsymbol{\nabla} \vo + ((\mathbb{D}:\nabla^2 \vo)\cdot\boldsymbol{n})\cdot\boldsymbol{\nabla} w - \mu(\boldsymbol{\nabla} \vo\otimes\boldsymbol{n}):(\boldsymbol{\nabla}\w\otimes\boldsymbol{n})~\mathrm{d}s\\& ~- \int_{\Lambda_h}\mean{\mathbb{D}:\nabla^2\w}:\jump{\boldsymbol{\nabla} \vo\otimes\boldsymbol{n}} + \mean{\mathbb{D}:\nabla^2r}:\jump{\boldsymbol{\nabla}\w\otimes\boldsymbol{n}}-\mu\jump{\boldsymbol{\nabla} \vo\otimes\boldsymbol{n}}:\jump{\boldsymbol{\nabla}\w\otimes\boldsymbol{n}}~\mathrm{d}s.
\end{aligned}
\end{equation}
In the above, $\otimes$ is the outer product; $\jump{v}=v_1-v_2$ and $\mean{v}=\frac{1}{2}(v_1+v_2)$ are operators that act on $\Lambda_h$, where $v_1$ and $v_2$ are the restriction of $v$ to cells $\Gamma_{1}$ and $\Gamma_{2}$ that share an interior facet in $\Lambda_h$, respectively; $\mu$ is a mesh dependent constant that we take to be $\mu=r(r+1)\lVert\mathbb{D}\rVert_\infty/h$. Once \eqref{eqn: variational form} is discretised, the resulting discrete generalised eigenvalue problem can be solved using a linear algebra package.

In order to solve the above, we generate body-fitted triangulations using \emph{Gmsh} \citep{10.1002/nme.2579}. We then discretise and solve \eqref{eqn: variational form} over the resulting triangulations, using the finite element package \textit{Gridap} \citep{Badia2020,Verdugo2022} in the \textit{Julia} programming language. We verify the formulation and implementation by comparing results to the Rayleigh--Ritz method \citep{Wilks_Meylan_Wegert_Challis_Thamwattana_2026}.

To extend the methods in Sections~\ref{greens_fn_sec}--\ref{coupled diffraction-radiation problem} to the case of arbitrarily-shaped plates, we approximate the body-fitted triangulation $\Gamma_h$ using a \textit{pixelised} triangulation $\Gamma_{\rm pix}$ with square elements of side length $h$. This approximation is constructed based on whether the midpoints of a larger uniform triangulation enclosing $\Gamma_h$ are inside or outside $\Gamma_h$. Figure~\ref{fig:body-fitted-to-voxelised} shows an illustration of the construction of $\Gamma_{\rm pix}$ from a body-fitted triangulation. Once we have solved for the eigenvalue pairs $\{\w_i,\omega_i\}$ over $\Gamma_h$, we construct a piece-wise constant interpolant of the modes $\w_i$ at the midpoints of $\Gamma_{\rm pix}$. Using this approach, the methods described in Sections~\ref{greens_fn_sec}--\ref{coupled diffraction-radiation problem} are almost verbatim with the exception that the sum in \eqref{integral_equation_submerged3} should be taken over elements of $\Gamma_{\rm pix}$. From an algorithmic point of view, this amounts to only assembling \eqref{K_numeric} for elements that are inside $\Gamma_{\rm pix}$. As in the case of rectangular plates, the main benefit of using a pixelised approximation of $\Gamma_h$ is that a significant number of elements in \eqref{K_numeric} can be re-used, which greatly reduces the computational overhead of integration and assembly of \eqref{K_numeric}.

\begin{figure}
    \centering
    \includegraphics[width=1\linewidth]{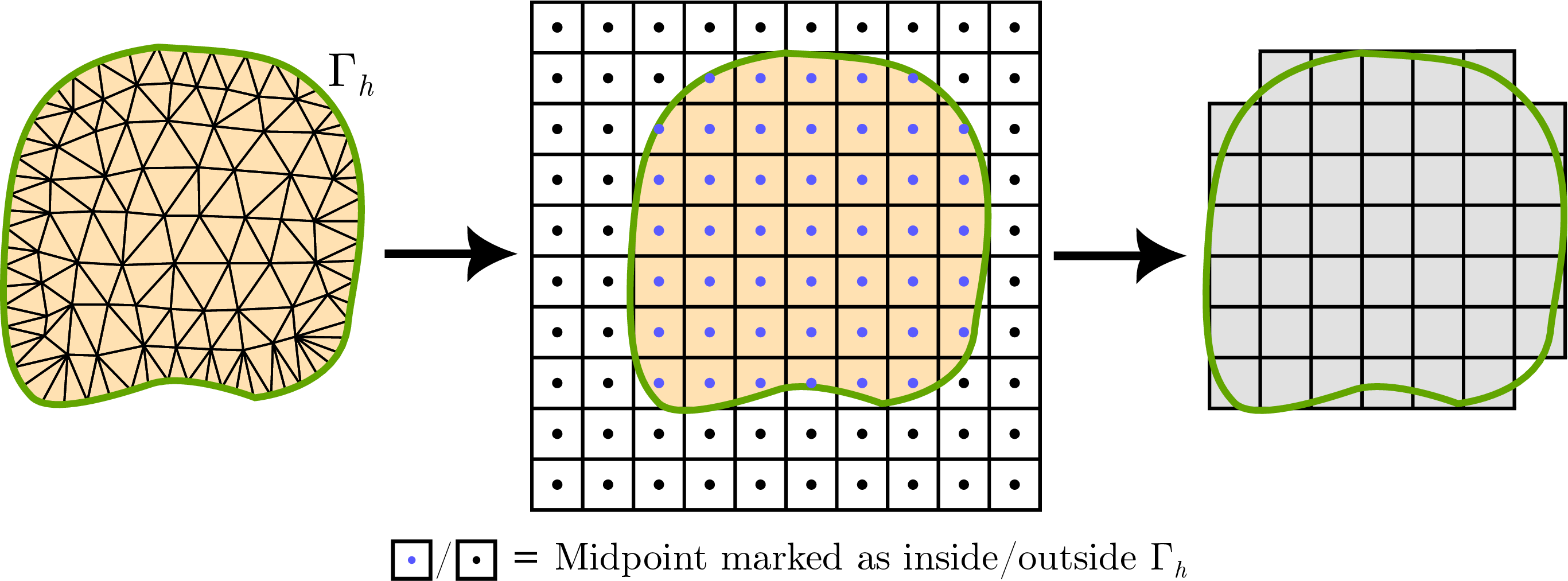}
    \caption{\change{Approximation of a body-fitted triangulation by square pixels. Pixels are marked based on whether their midpoint is inside or outside the boundary (shown in green) of the body-fitted triangulation.}}
    \label{fig:body-fitted-to-voxelised}
\end{figure}
\end{changeenv}
\section{Validation}
In cylindrical coordinates $(x,y,z)=(r\cos\theta,r\sin\theta,z)$, the scattered wave is asymptotically \citep{Mei2005}
\begin{align}
\phi-\phi^{\rm inc}\sim-\frac{\upi gA}{\omega\cosh(kH)}\cosh(k(z+H))\sqrt{\frac{2}{\pi k r}}f(\theta)\e^{\upi k r-\upi \pi/4},
\end{align}
as $kr\to\infty$, \change{where $A$ is the amplitude of the incident wave} and where the far field pattern $f(\theta)$ can be determined from
\begin{equation}
f(\theta)=\frac{-k^3\sinh(kH)\sinh(k(H-d))}{\omega(2kH+\sinh(2kH))}\int_\Gamma\llbracket \phi(\mathbf{x^\prime})\rrbracket \e^{-\upi k r(\mathbf{x^\prime})\cos(\theta(\mathbf{x}^\prime)-\theta)}\upd S_{\mathbf{x}^\prime}.
\end{equation}
Conservation of energy implies that for an incident plane wave of the form
\begin{equation}
\phi^{\rm inc}(r,\theta,z)=-\frac{\upi gA}{\omega\cosh(kH)}\cosh(k(z+H))\e^{\upi k r\cos(\theta-\chi)},
\end{equation}
where $\chi$ is the incident angle, the optical theorem holds, which is \citep{Mei2005}
\begin{equation}
\sigma_s\coloneqq\frac{1}{2\pi}\int_{-\pi}^\pi |f(\theta)|^2\upd\theta=-\Re\{f(\chi)\},
\end{equation}
where $\sigma_s$ is the scattering cross section. We use this identity to verify our computations.

\begin{figure}
    \centering
    \includegraphics[width=\textwidth]{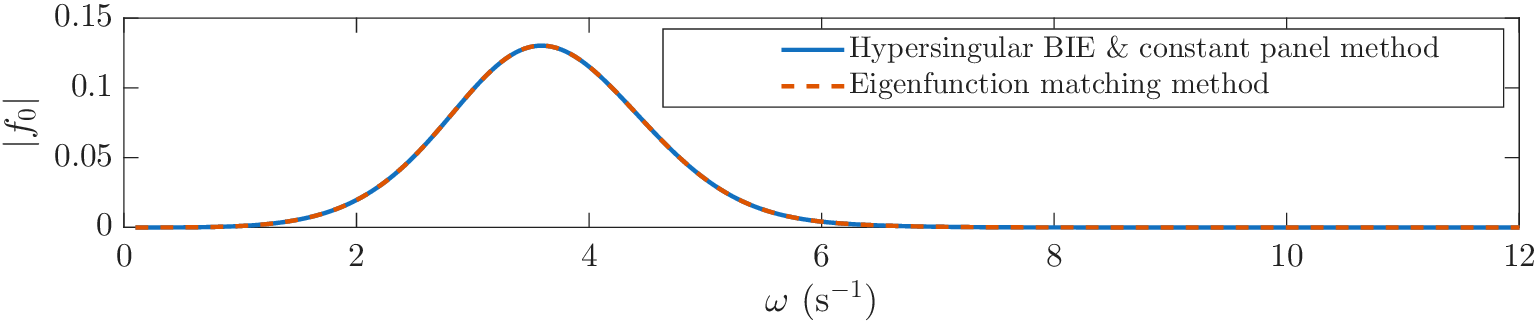}
    \caption{Scattering amplitude $|f_0|$ as a function of frequency for a circular rigid disc of radius $1$\,m, submergence depth $d=1$\,m, and fluid depth $H=2$\,m, computed using the presented hypersingular boundary integral equation (BIE) and constant panel method and the eigenfunction matching method.}
    \label{fig:validation}
\end{figure}

\begin{figure}
    \centering
    \includegraphics[width=0.7\linewidth]{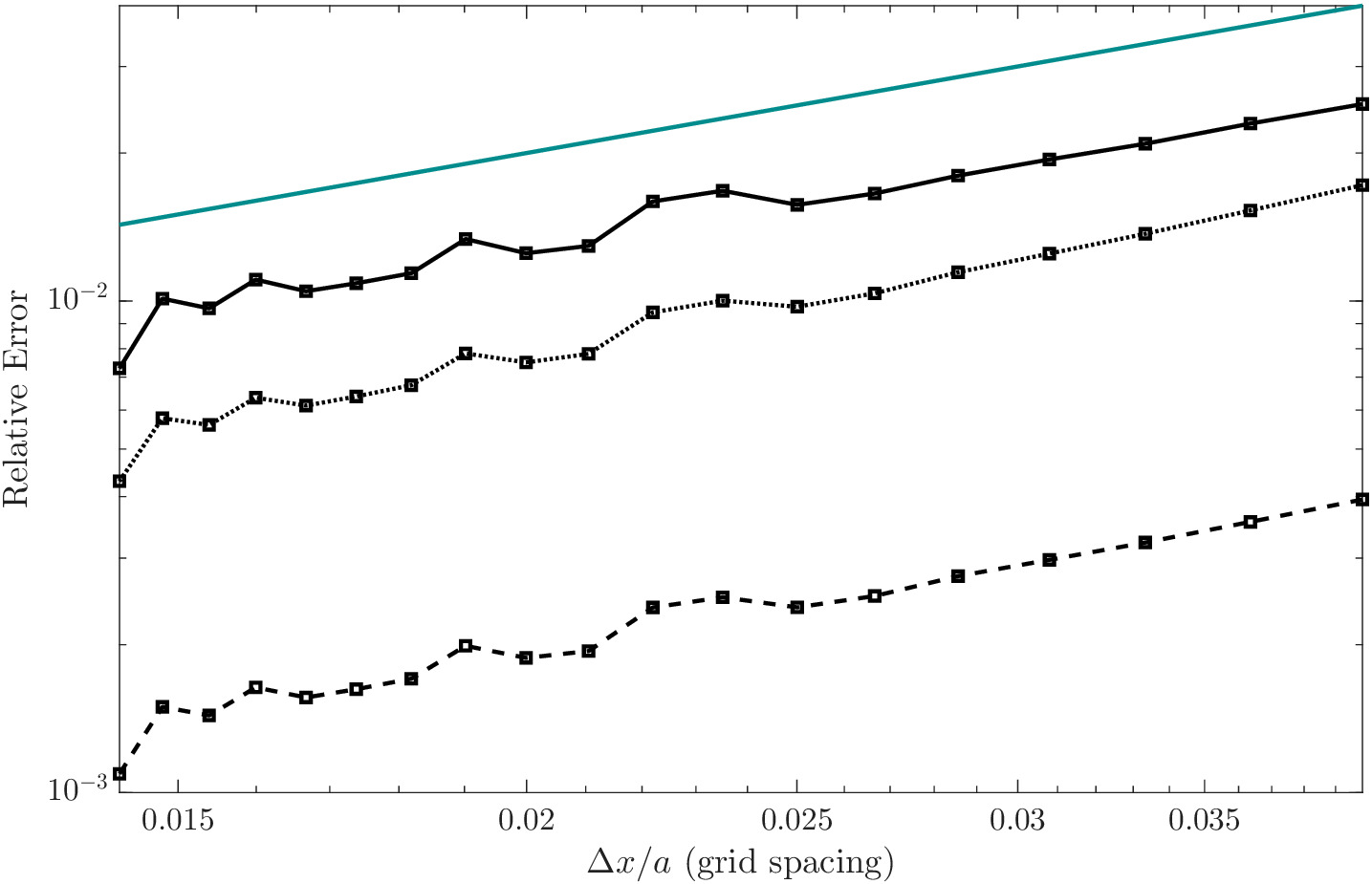}
    \caption{\change{Relative error of $f_0$ in terms of the nondimensionalised grid spacing $\Delta x/a$ for (solid line) $\omega=1$\,s$^{-1}$, (dashed line) $\omega=5$\,s$^{-1}$ and (dotted line) $\omega=9$\,s$^{-1}$. The line Relative Error$=\Delta x/a$ is shown as a solid blue line for comparison, indicating that convergence is approximately $O(\Delta x)$. The parameters are as in Figure \ref{fig:validation}. The reference values of $f_0$ were obtained using the eigenfunction matching method and refined using Richardson extrapolation.}}
    \label{fig:convergence}
\end{figure}

To validate our method, we apply it to the problem of a submerged rigid disc \change{of radius $a$}. To do so, the disc is discretised into squares and the diffraction problem is solved. For comparison, code based on the eigenfunction matching method is used \citep{wikiwaves}. Results shown are for a radially symmetric incident wave of the form
\begin{equation}
\phi^{\rm inc}(r,\theta,z)=-\frac{\upi gA}{\omega\cosh(kH)}\cosh(k(z+H))\mathrm{J}_0(kr),
\end{equation}
which for the submerged disc generates a radially symmetric scattered wave with $f(\theta)=f_0$ being constant. Agreement between the methods shown in Figure \ref{fig:validation} validates our method for the hypersingular integral equations, because the same matrix $K$ arises for both the diffraction and radiation problems. Note that the method for determining the modes and frequencies of vibration of the plate was validated by \citet{Wilks_Meylan_Wegert_Challis_Thamwattana_2026} using results of \citet{LEISSA1973257} and \citet{10.1115/1.4053090}. \change{A plot showing the relative error of $f_0$ as a function of the grid spacing $\Delta x$ is also plotted in Figure \ref{fig:convergence}, which shows $O(\Delta x)$ convergence which is characteristic of constant panel methods. For the remainder of this paper, we will discretise square plates into $120\times 120$ grids, yielding $\Delta x/a\approx 0.0083$, where $a$ is the side length of the square. Arbitrarily-shaped plates are discretised using a similar grid resolution.}

\section{Results and Discussion}\label{results}
\begin{figure}
    \centering
    \includegraphics[width=\linewidth]{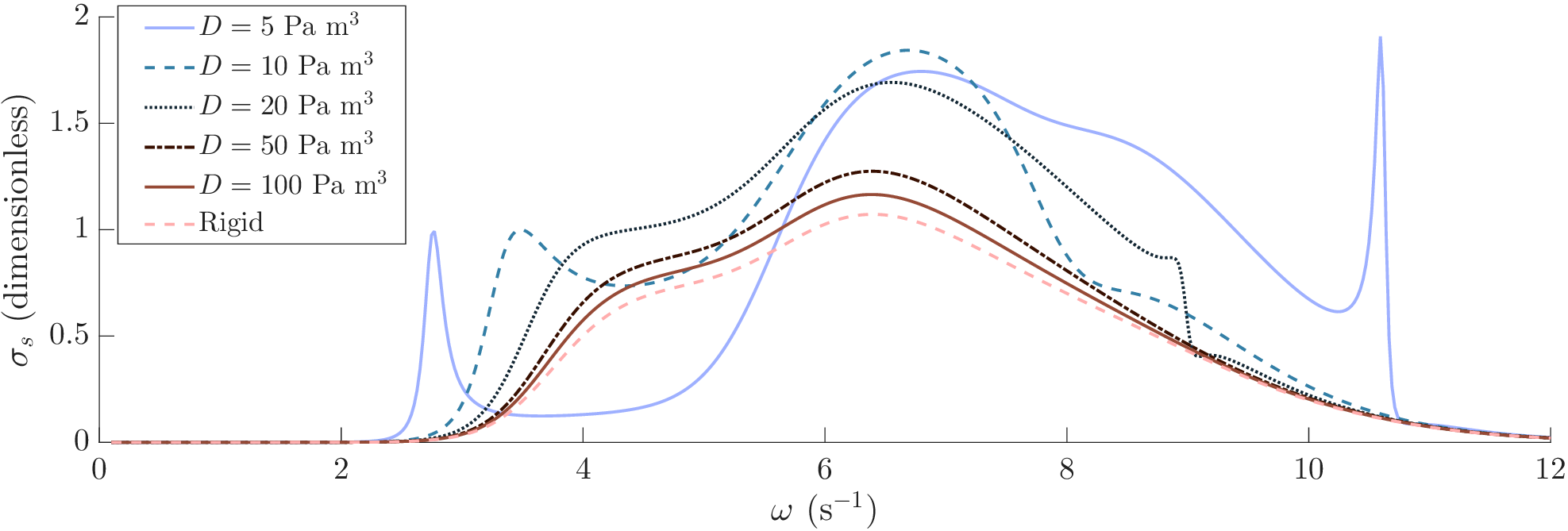}
    \caption{Scattering cross sections for \change{square isotropic plates with side length $a=1$\,m, submergence $d=0.2$\,m and water depth $H=2$\,m for a range of values of the plate rigidity $D$, with clamped boundaries}.}
    \label{fig:scs_isotropic}
\end{figure}

\begin{figure}
    \centering
    \includegraphics[width=\linewidth]{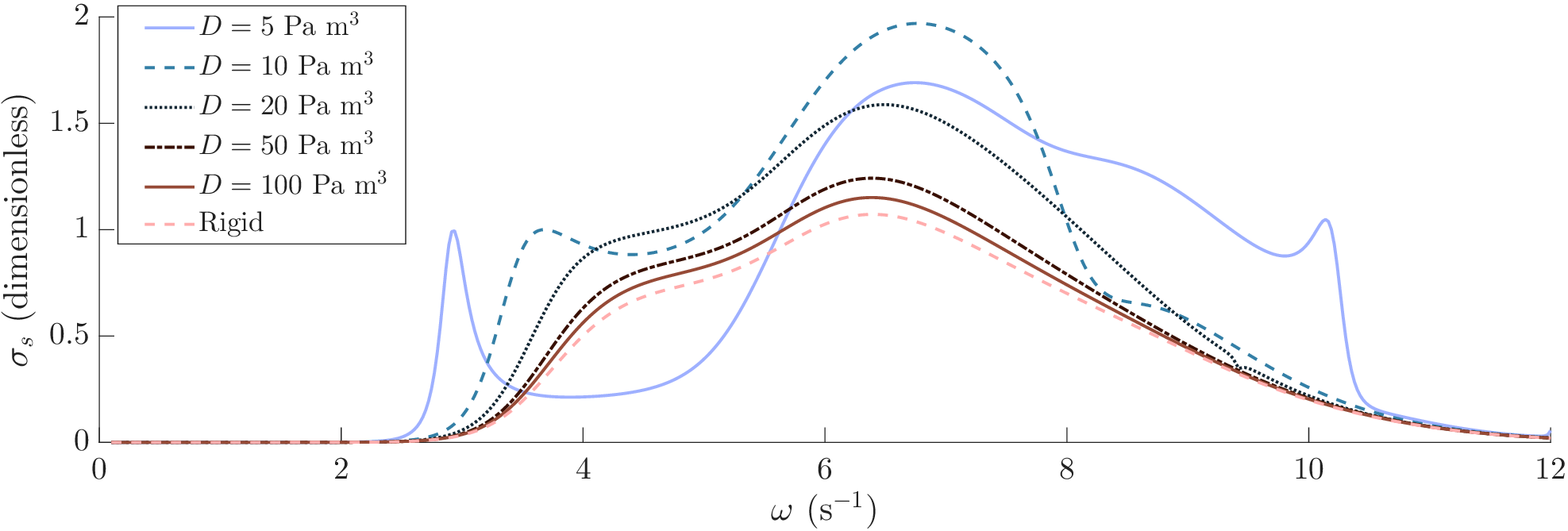}
    \caption{As in Figure \ref{fig:scs_isotropic} but for anisotropic plates.}
    \label{fig:scs_anisotropic}
\end{figure}

\begin{figure}
    \centering
    \includegraphics[width=\linewidth]{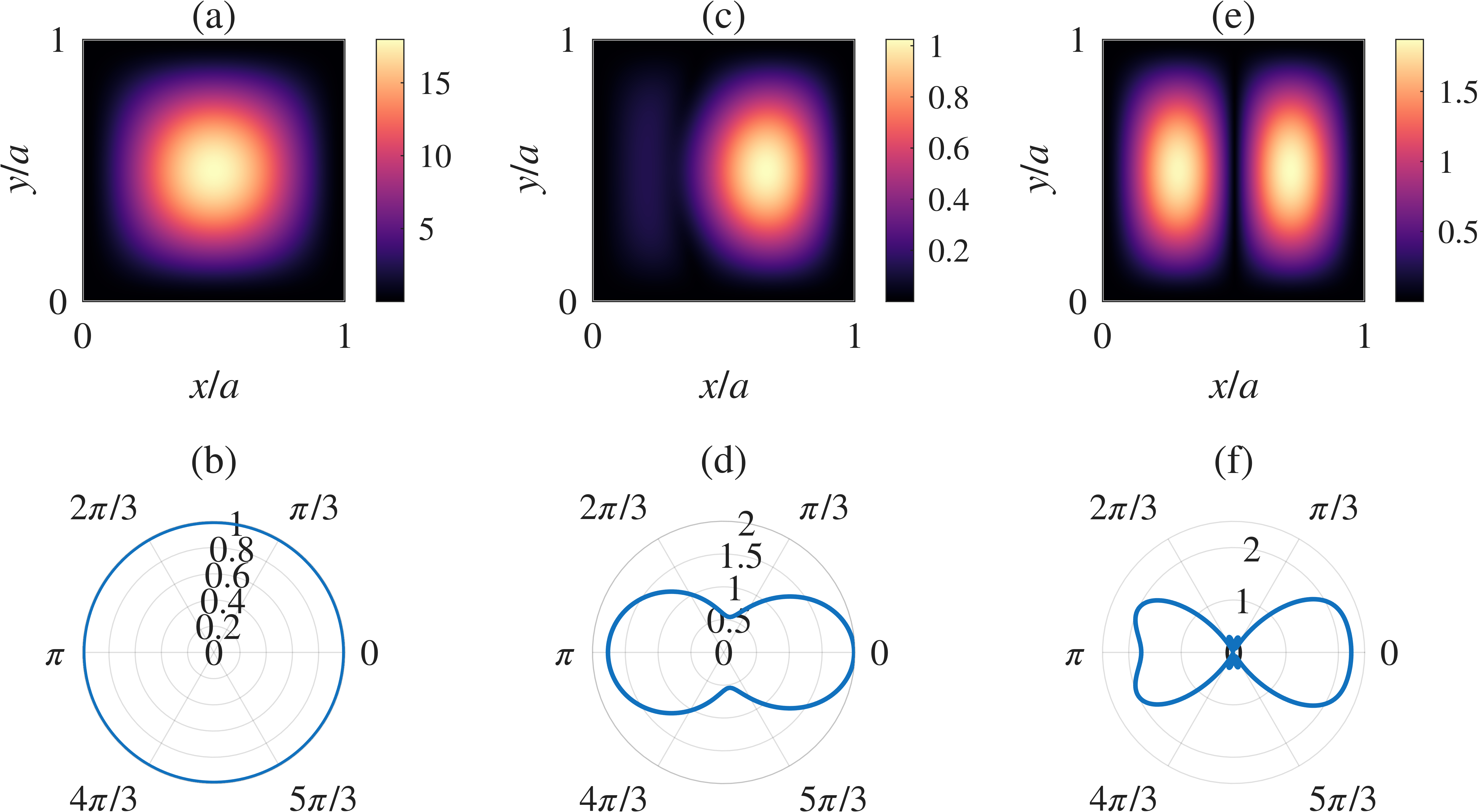}
    \caption{(a,c,e) Nondimensionalised vertical plate displacements $\w(x,y)/A$ and (b,d,f) far field patterns $|f(\theta)|$ at the resonant frequencies (a,b) $\omega=2.77$\,s$^{-1}$  (c,d)  $\omega=6.80$\,s$^{-1}$ and (e,f)  $\omega=10.59$\,s$^{-1}$\change{, for clamped boundary conditions.} All parameters are as in Figure \ref{fig:scs_isotropic} with $D=5$\,Pa\,m$^{3}$.}
    \label{fig:isotropic_displacement_ff}
\end{figure}

\begin{figure}
    \centering
    \includegraphics[width=\linewidth]{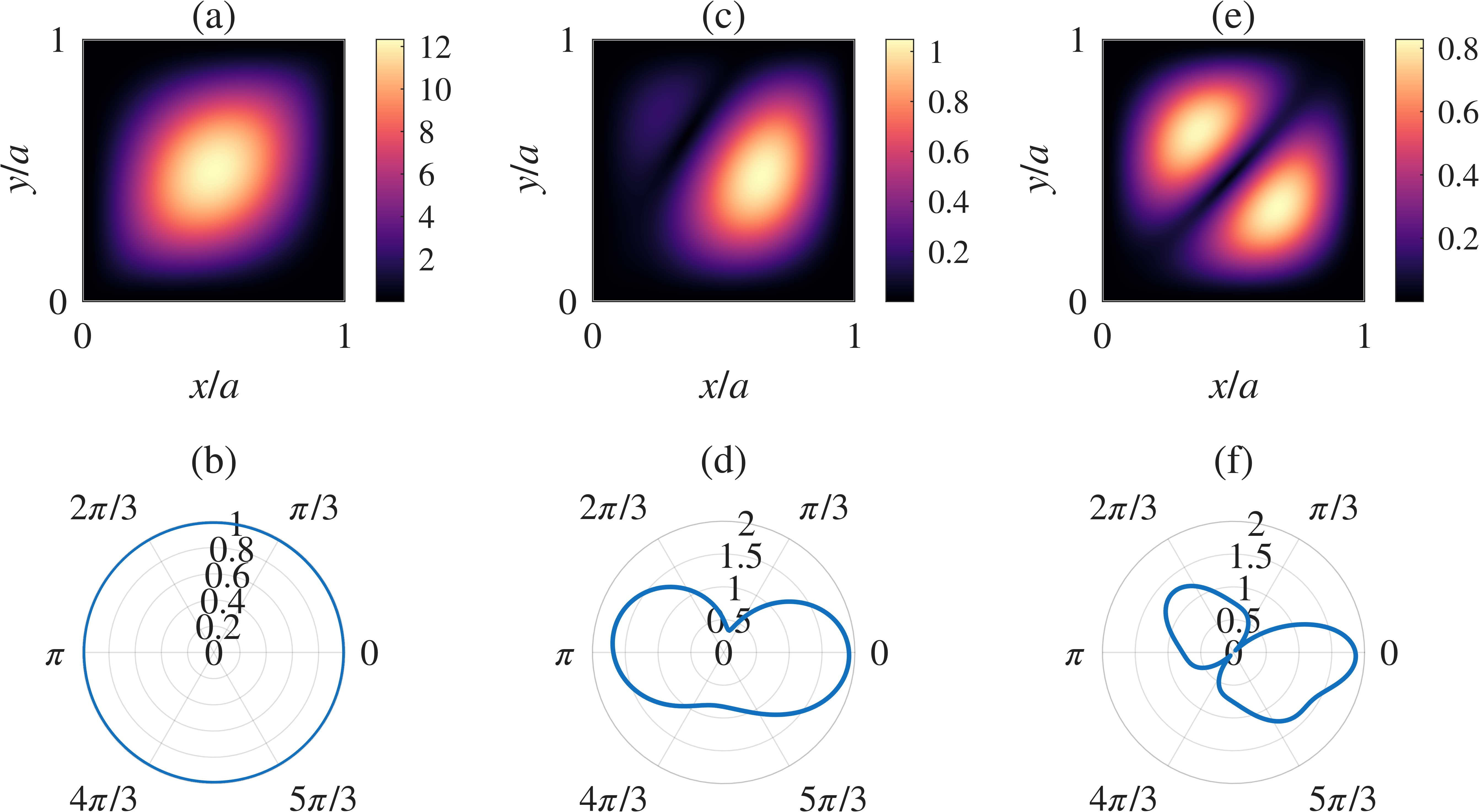}
    \caption{As in Figure \ref{fig:isotropic_displacement_ff}, but for the anisotropic plate with $D=5$\,Pa\,m$^{3}$, at the resonant frequencies (a,b) $\omega=2.9379$\,s$^{-1}$, (c,d) $\omega=6.7535$\,s$^{-1}$ and (e,f) $\omega=10.1399$\,s$^{-1}$.}
    \label{fig:anisotropic_displacement_ff}
\end{figure}

For the results, the incident wave is assumed to be a plane wave of the form
\begin{equation}
\phi^{\rm inc}(r,\theta,z)=-\frac{\upi gA}{\omega\cosh(kH)}\cosh(k(z+H))\e^{\upi kx}.
\end{equation}
We set the fluid depth $H=2$\,m \change{and} the plate depth to be $0.2$\,m. We write the rigidity coefficients as $D_{ij\change{kl}}=D \tilde{D}_{ij\change{kl}}$, where $D$ has units Pa\,m$^{3}$ and is used for scaling, while nondimensional values $\tilde{D}_{ij\change{kl}}$ determine the (an)isotropy of the plate and are given in Table \ref{tab:rigidity_coeffs}. We set the area density of the plate to be $\rho h=1$\,kg\,m$^{-2}$. \change{We begin by giving results for square plates of the form $\Gamma'=[0,a]^2$, with $a=1$\,m, which could serve as benchmark calculations}. The plots of the scattering cross section $\sigma_s$ for the isotropic and anisotropic cases \change{with all edges clamped} are shown in Figures \ref{fig:scs_isotropic} and \ref{fig:scs_anisotropic}, respectively. These figures also contain the scattering cross section associated with the rigid case for comparison, namely, the one associated with $\phi^{\rm di}$, which is the limiting case for large $D$. Note that peaks in the scattering cross section $\sigma_s$ indicate resonant frequencies in the underlying system, i.e., there is a local maximum of scattered wave energy. We consider further these resonant frequencies for the isotropic and anisotropic plates with $D=5$\,Pa\,m$^{3}$ are considered further in Figures \ref{fig:isotropic_displacement_ff} and \ref{fig:anisotropic_displacement_ff}, respectively, where we have plotted the \change{nondimensionalised vertical displacement $\w(x,y)/A$} and the far field pattern $f(\theta)$. The effect of anisotropy in breaking the symmetry of the problem is clear (note that the incident wave has reflective symmetry across $y=b/2$, but the response does not).

\begin{figure}
    \centering
    \includegraphics[width=\linewidth]{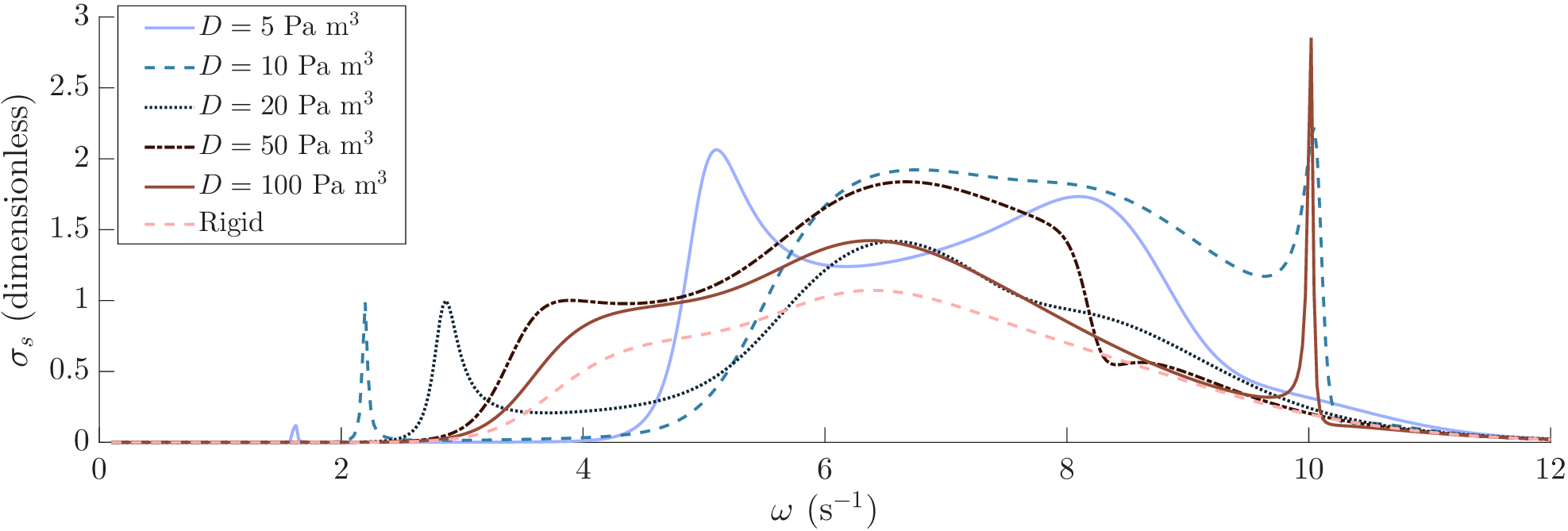}
    \caption{\change{Scattering cross sections for isotropic plates with $a=1$\,m, $d=0.2$\,m, $H=2$\,m for a range of values of $D$, with simply supported boundaries.}}
    \label{fig:scs_isotropic_SS}
\end{figure}

\begin{figure}
    \centering
    \includegraphics[width=\linewidth]{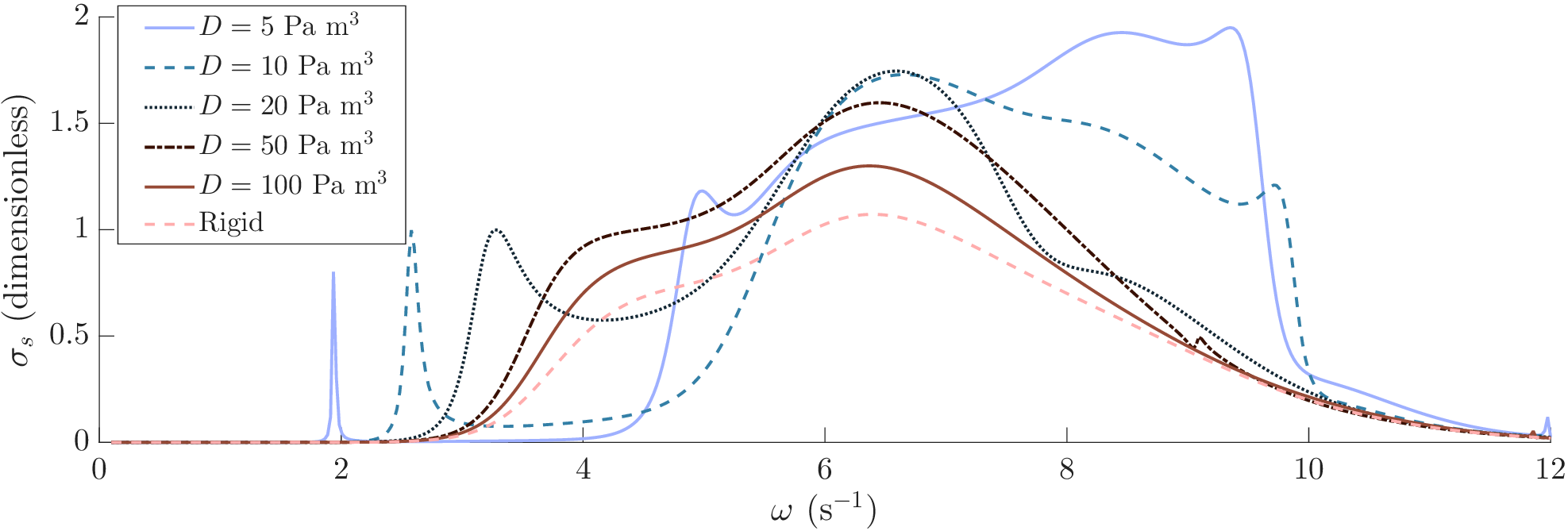}
    \caption{\change{As in Figure \ref{fig:scs_isotropic_SS} but for anisotropic plates.}}
    \label{fig:scs_anisotropic_SS}
\end{figure}

\begin{figure}
    \centering
    \includegraphics[width=\linewidth]{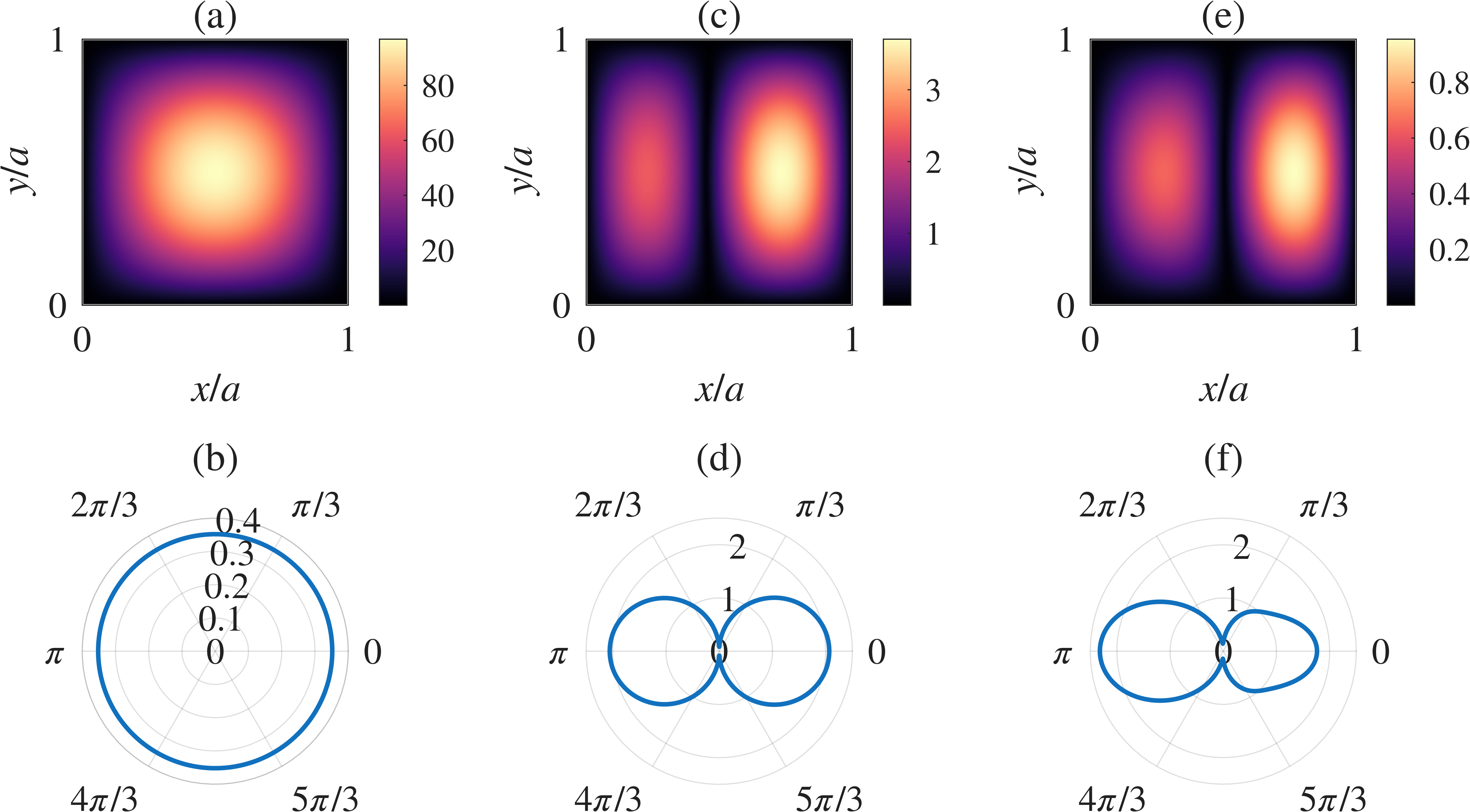}
    \caption{\change{(a,c,e) Nondimensionalised vertical plate displacements $\w(x,y)/A$ and (b,d,f) far field patterns $|f(\theta)|$ at the resonant frequencies (a,b) $\omega=1.6263$\,s$^{-1}$ (c,d) $\omega=5.1080$\,s$^{-1}$ and (e,f) $\omega=8.0890$\,s$^{-1}$, for simply supported boundary conditions. All parameters are as in Figure \ref{fig:scs_isotropic_SS} with $D=5$\,Pa\,m$^{3}$.}}
    \label{fig:isotropic_displacement_ff_SS}
\end{figure}

\begin{figure}
    \centering
    \includegraphics[width=\linewidth]{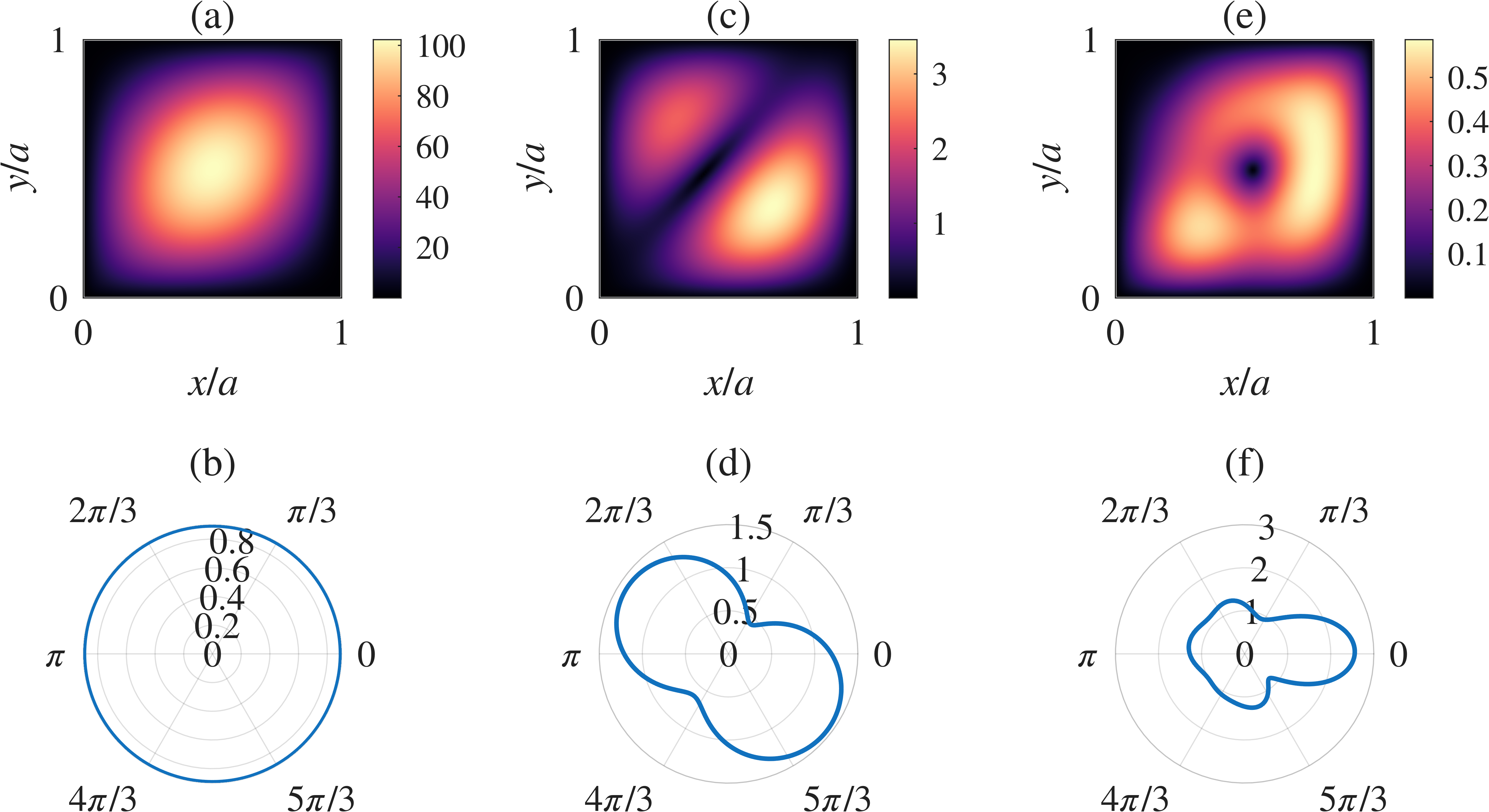}
    \caption{\change{As in Figure \ref{fig:isotropic_displacement_ff_SS}, but for the anisotropic plate with $D=5$\,Pa\,m$^{3}$, at the resonant frequencies (a,b) $\omega=1.9363$\,s$^{-1}$ (c,d) $\omega=4.9888$\,s$^{-1}$ and (e,f) $\omega=8.4467$\,s$^{-1}$.}}
    \label{fig:anisotropic_displacement_ff_SS}
\end{figure}

\begin{figure}
    \centering
    \includegraphics[width=\linewidth]{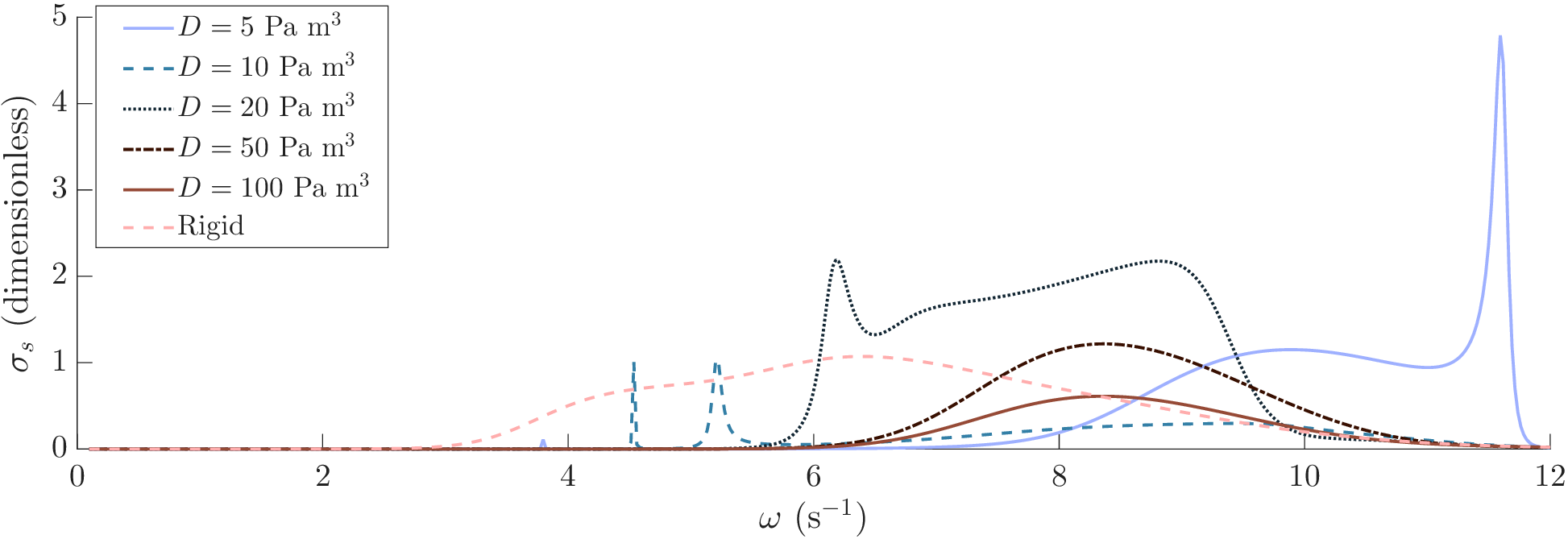}
    \caption{\change{Scattering cross sections for isotropic plates with $a=1$\,m, $d=0.2$\,m, $H=2$\,m for a range of values of $D$, with free boundaries. Note that for free boundaries, the limiting case for large $D$ is no longer the rigid fixed plate (which is included above as in previous figures), but the rigid plate which can move in heave, pitch and roll.}}
    \label{fig:scs_isotropic_F}
\end{figure}

\begin{figure}
    \centering
    \includegraphics[width=\linewidth]{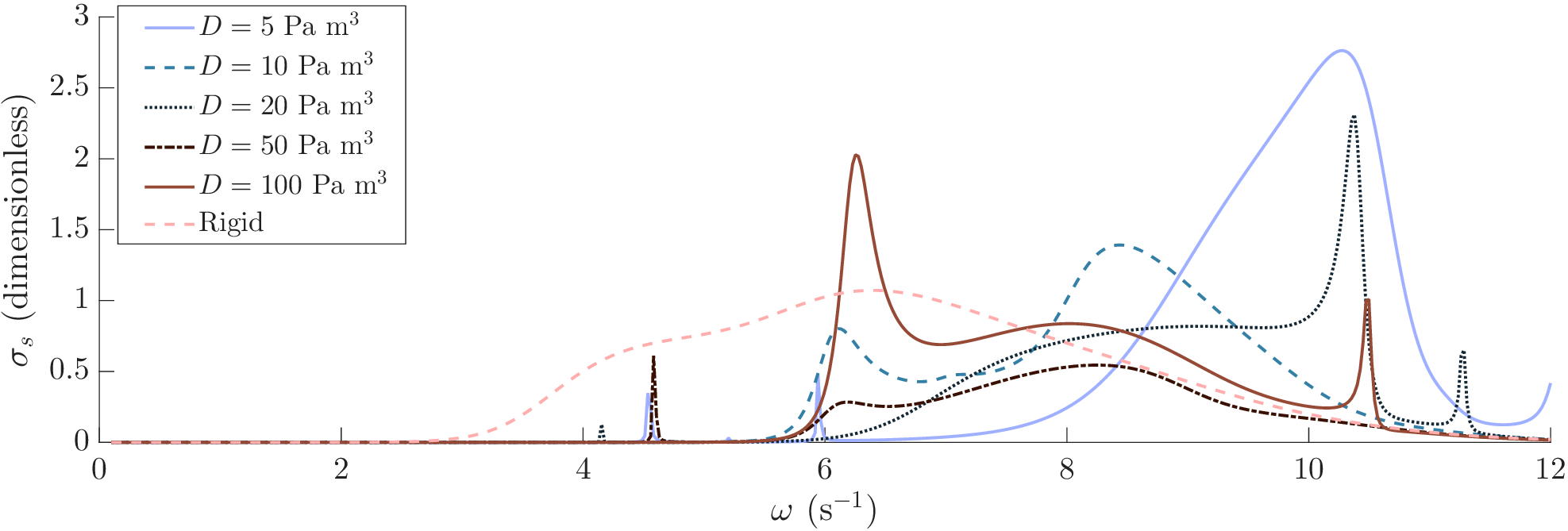}
    \caption{\change{As in Figure \ref{fig:scs_isotropic_F} but for anisotropic plates.}}
    \label{fig:scs_anisotropic_F}
\end{figure}

\begin{figure}
    \centering
    \includegraphics[width=\linewidth]{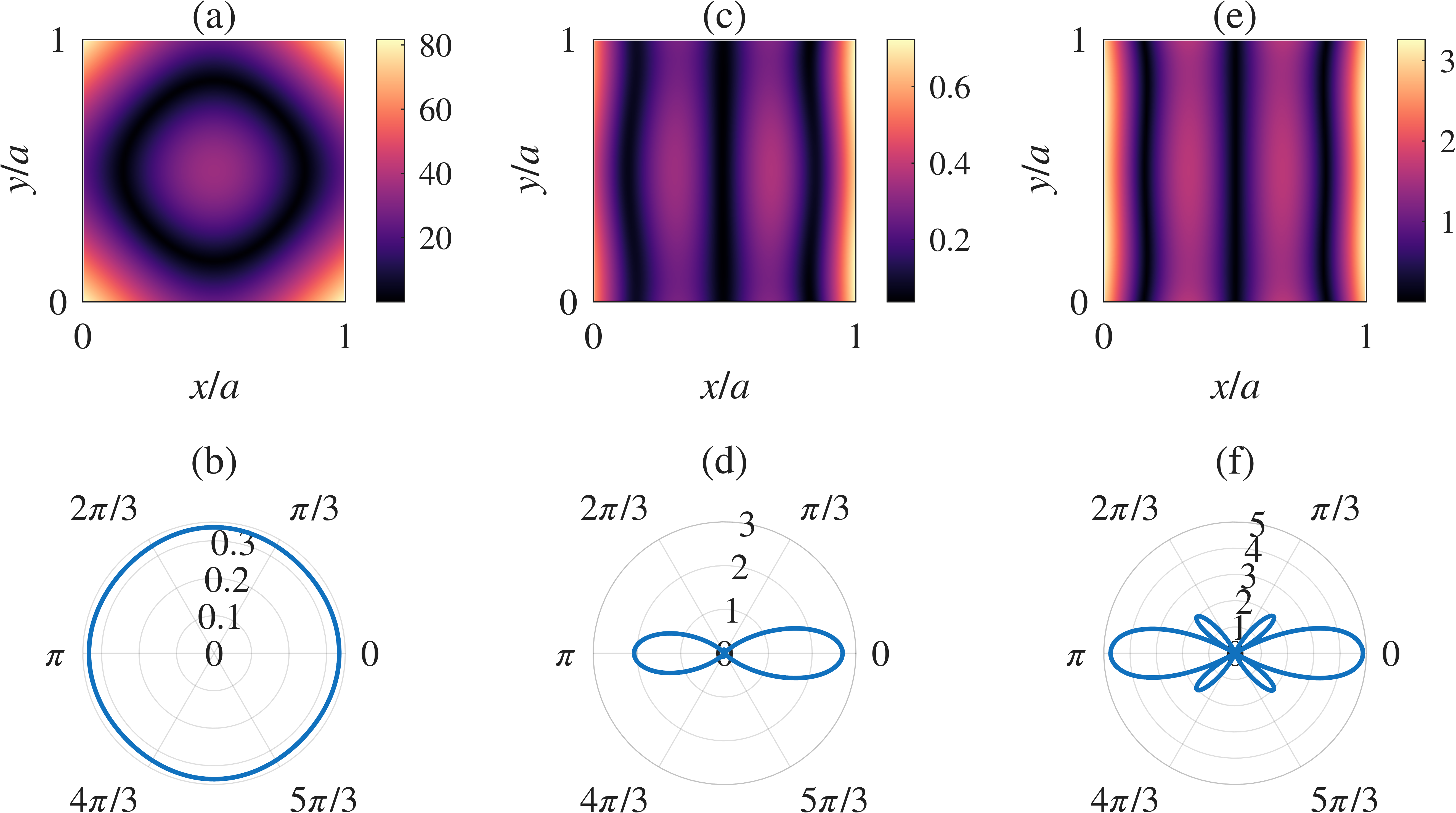}
    \caption{\change{(a,c,e) Nondimensionalised vertical plate displacements $\w(x,y)/A$ and (b,d,f) far field patterns $|f(\theta)|$ at the resonant frequencies (a,b) $\omega=3.7964$\,s$^{-1}$ (c,d) $\omega=9.8776$\,s$^{-1}$ and (e,f) $\omega=11.5946$\,s$^{-1}$, for free edge boundary conditions. All parameters are as in Figure \ref{fig:scs_isotropic_F} with $D=5$\,Pa\,m$^{3}$.}}
    \label{fig:isotropic_displacement_ff_F}
\end{figure}

\begin{figure}
    \centering
    \includegraphics[width=\linewidth]{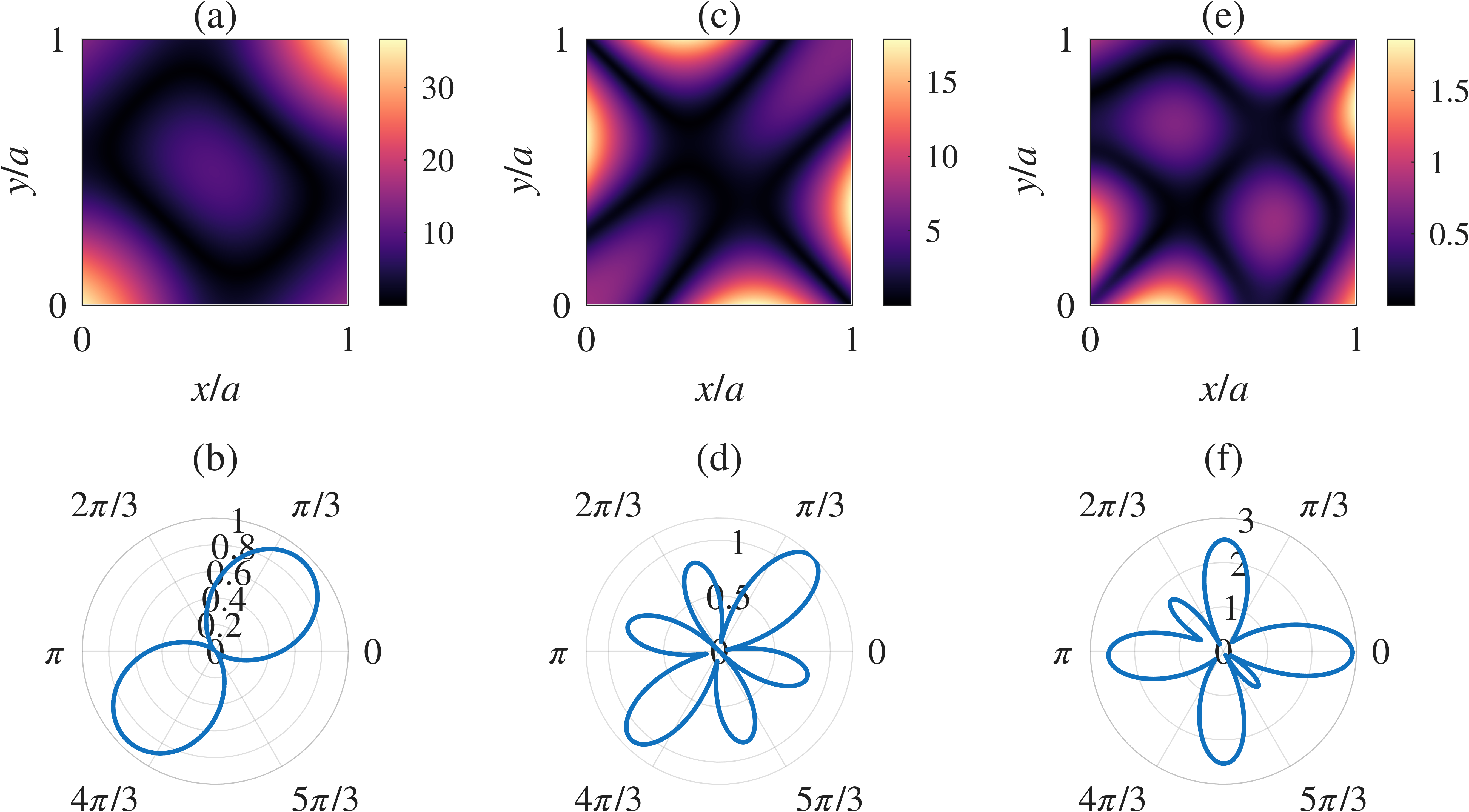}
    \caption{\change{As in Figure \ref{fig:isotropic_displacement_ff_F}, but for the anisotropic plate with $D=5$\,Pa\,m$^{3}$, at the resonant frequencies (a,b) $\omega=4.5357$\,s$^{-1}$ (c,d) $\omega=5.9427$\,s$^{-1}$ and (e,f) $\omega=10.2830$\,s$^{-1}$.}}
    \label{fig:anisotropic_displacement_ff_F}
\end{figure}

\change{Next, we repeat these calculations for different boundary conditions. Figures \ref{fig:scs_isotropic_SS} and \ref{fig:scs_anisotropic_SS} show the scattering cross sections for isotropic and anisotropic plates, respectively, with simply supported edges. The plate displacements and far field patterns associated with the resonant frequencies for these cases with $D=5$\,Pa\,m$^{3}$ are shown in Figures \ref{fig:isotropic_displacement_ff_SS} and \ref{fig:anisotropic_displacement_ff_SS}. Lastly, Figures \ref{fig:scs_isotropic_F} and \ref{fig:scs_anisotropic_F} show the scattering cross sections for isotropic and anisotropic plates, respectively, with free edges. Their responses at chosen resonant frequencies for the case $D=5$\,Pa\,m$^{3}$ are further examined in Figures \ref{fig:isotropic_displacement_ff_F} and \ref{fig:anisotropic_displacement_ff_F}, respectively. In all cases we observe that the anisotropy of the plate breaks the symmetry of the solution.}

\begin{figure}
    \captionsetup[subfigure]{margin={-0.75cm, 0cm}}
    \centering
    \begin{subfigure}{0.3\textwidth}
        \centering
        \caption{}
        \label{mixed bcs isotropic}
        \includegraphics[width=\linewidth]{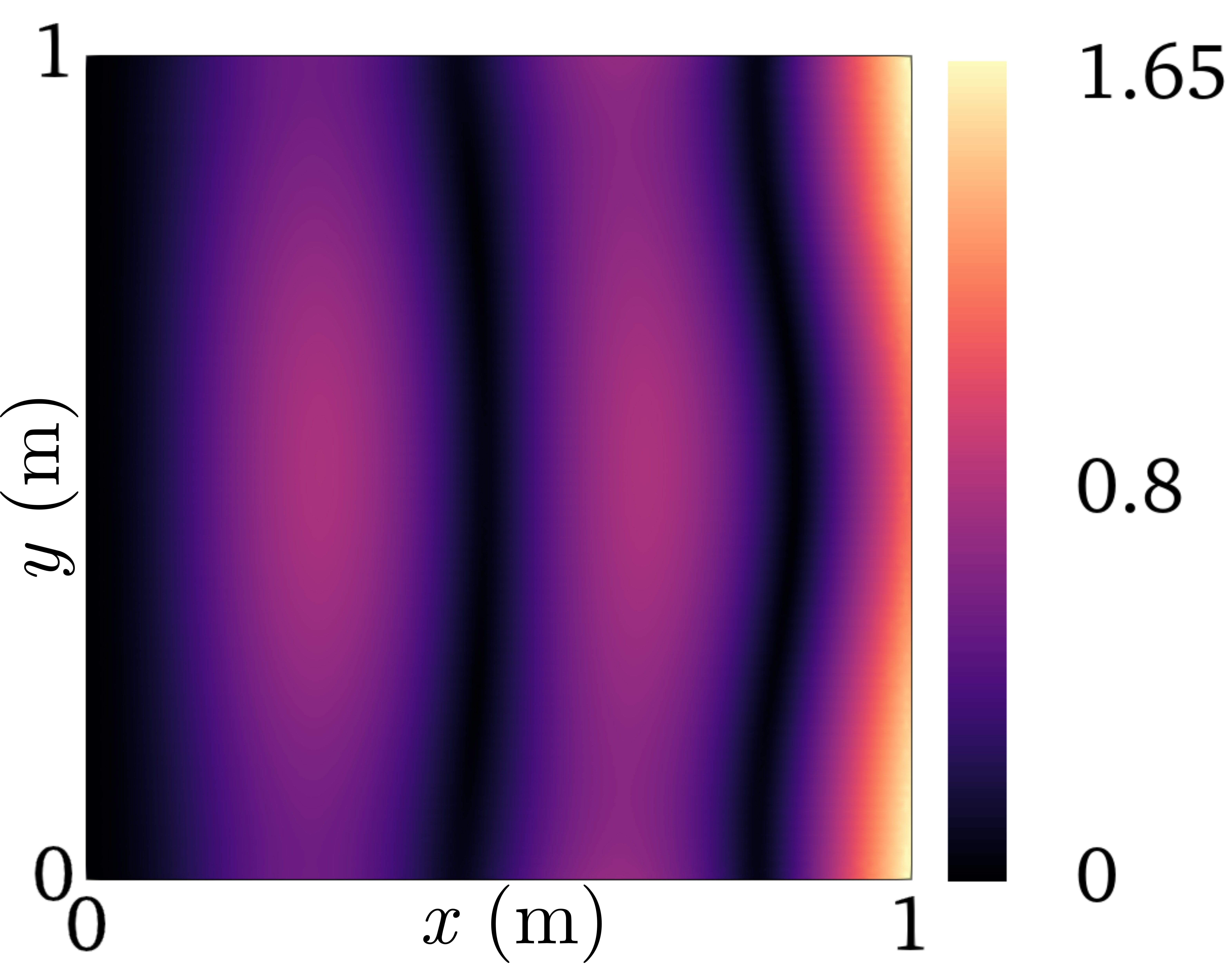}
    \end{subfigure}
    \begin{subfigure}{0.3\textwidth}
        \centering
        \caption{}
        \label{mixed bcs anisotropic}
        \includegraphics[width=\linewidth]{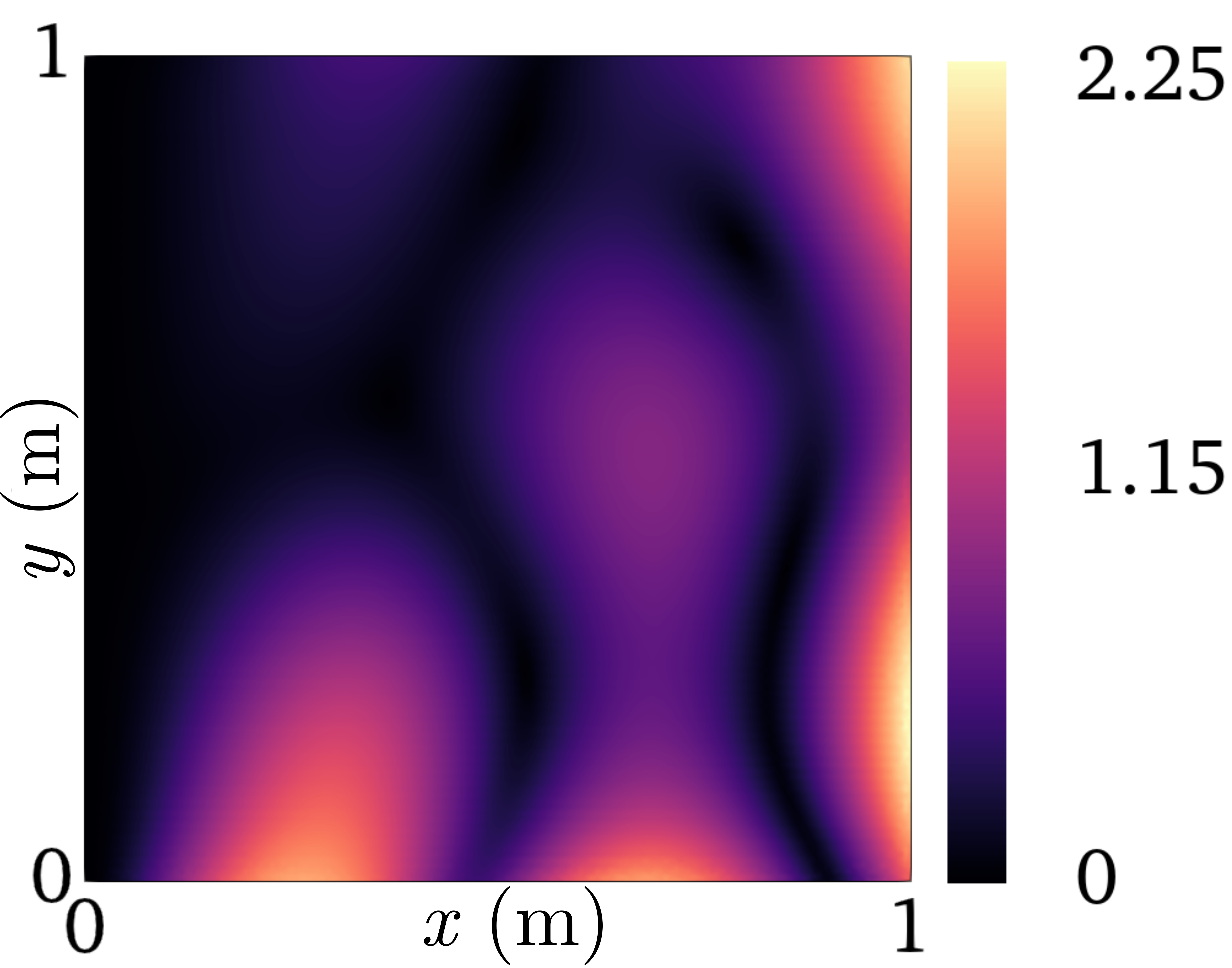}
    \end{subfigure}
    \caption{\change{Nondimensionalised vertical plate displacements $\w(x,y)/A$ for an (a) isotropic and (b) anisotropic plate with mixed boundary conditions at a frequency $\omega=10$\,s$^{-1}$ and rigidity scaling $D=5$\,Pa\,m$^{3}$. Here, the left edge is clamped while the remaining boundary edges are free. Here, the finite element method is used to compute the dry modes.}}
    \label{mixed bcs}
\end{figure}

\begin{figure}
    \captionsetup[subfigure]{margin={-0.75cm, 0cm}}
    \centering
    \begin{subfigure}{0.3\textwidth}
        \centering
        \caption{}
        \label{disk_clamped}
        \includegraphics[width=\linewidth]{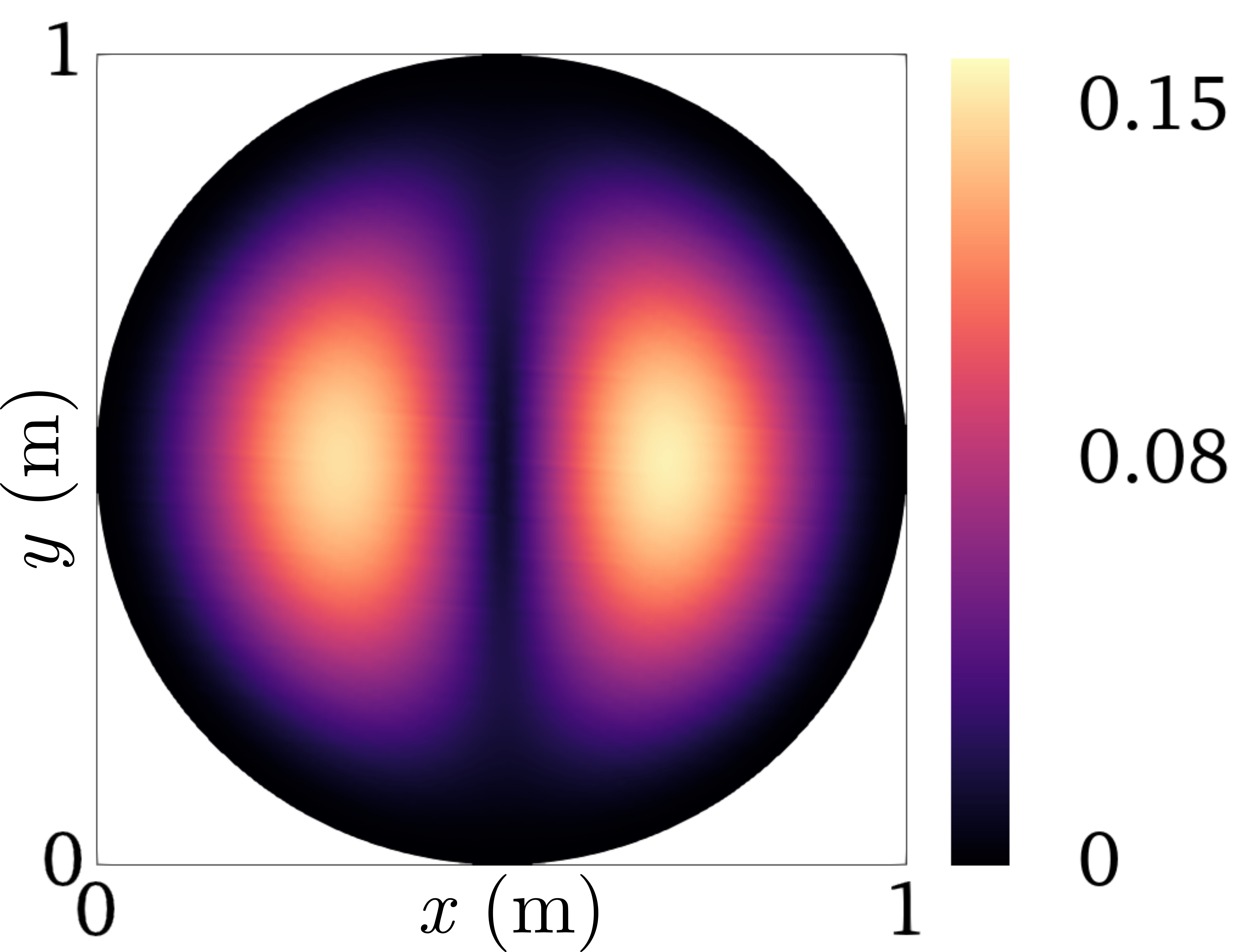}
    \end{subfigure}
    \begin{subfigure}{0.3\textwidth}
        \centering
        \caption{}
        \label{disk_free}
        \includegraphics[width=\linewidth]{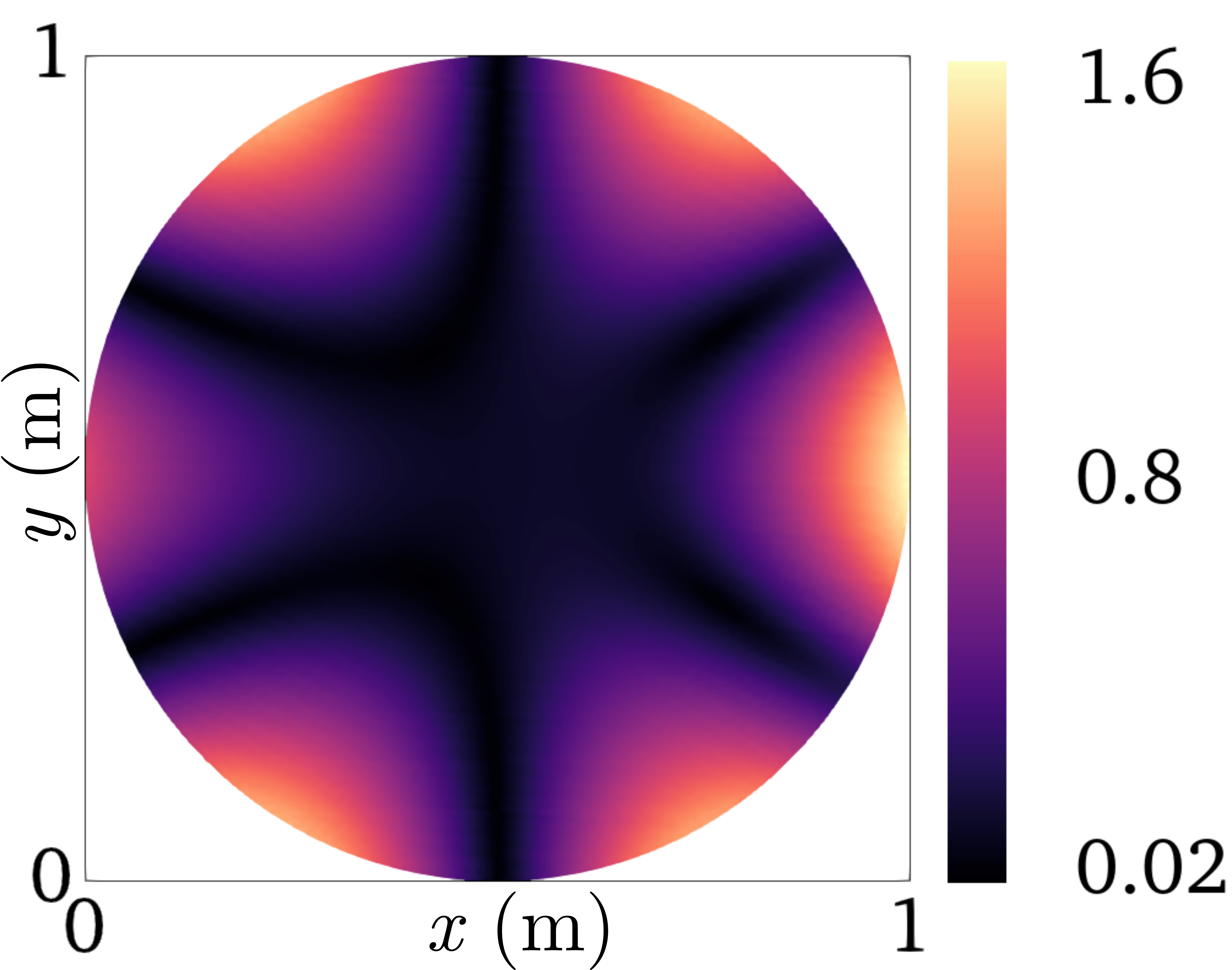}
    \end{subfigure}
    \caption{\change{Nondimensionalised vertical plate displacements $\w(x,y)/A$ for an isotropic disc with (a) clamped boundary conditions and (b) free boundary conditions at a frequency $\omega=10$\,s$^{-1}$ and rigidity scaling $D=5$\,Pa\,m$^{3}$.}}
    \label{disk isotropic}
\end{figure}

\begin{figure}
    \captionsetup[subfigure]{margin={-1cm, 0cm}}
    \centering
    \begin{subfigure}{0.495\textwidth}
        \centering
        \caption{}
        \label{annulus mixed isotropic}
        \includegraphics[width=\linewidth]{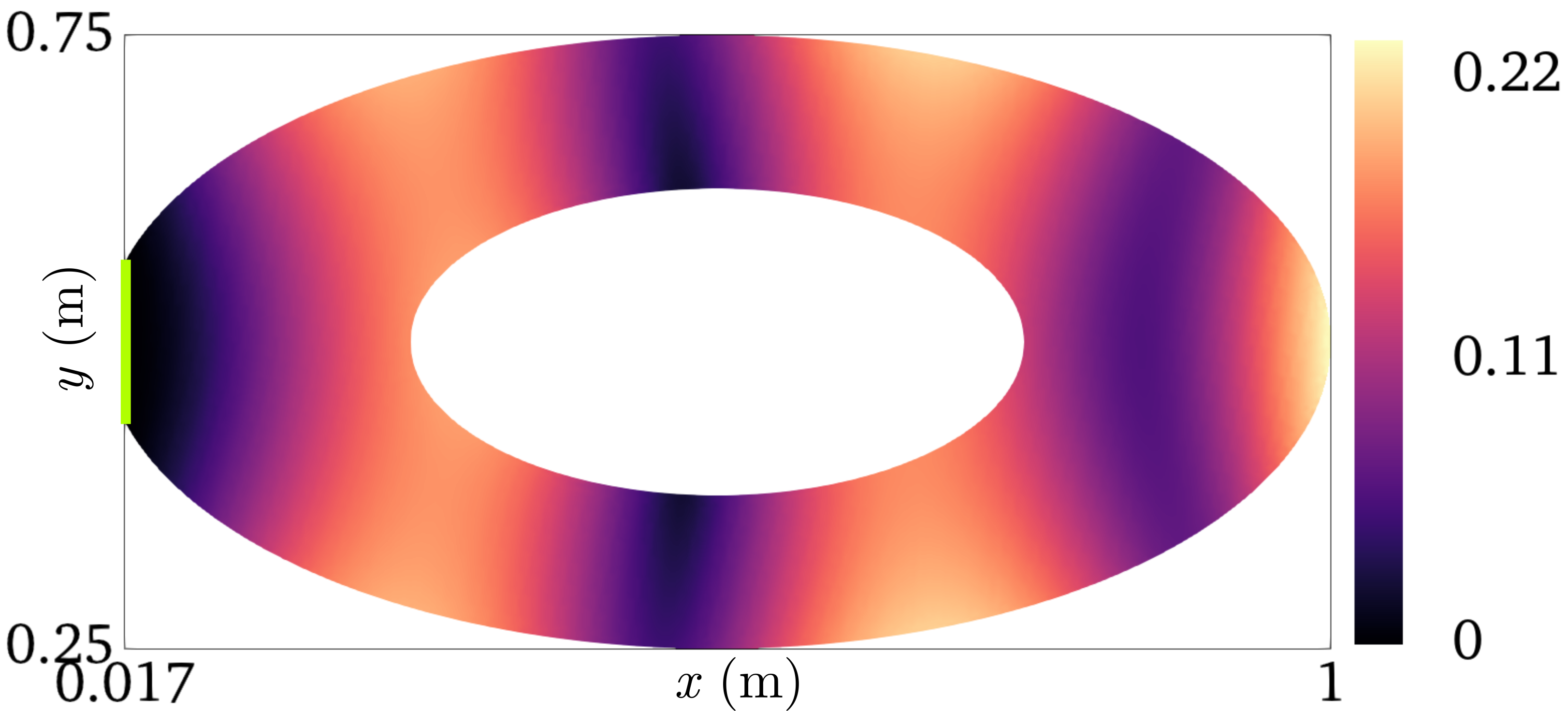}
    \end{subfigure}
    \begin{subfigure}{0.495\textwidth}
        \centering
        \caption{}
        \label{annulus mixed anisotropic}
        \includegraphics[width=\linewidth]{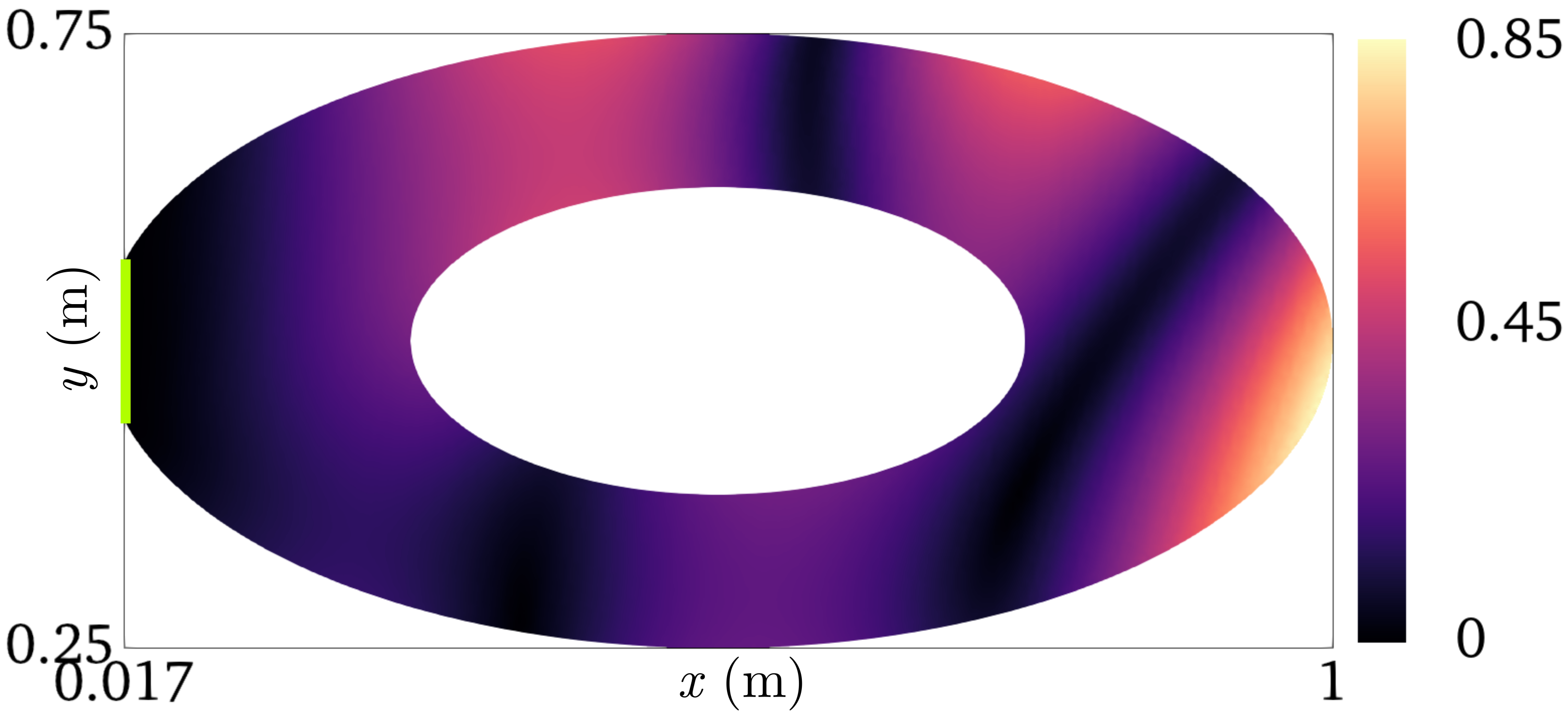}
    \end{subfigure}
    \caption{\change{Nondimensionalised vertical plate displacements $\w(x,y)/A$ for an (a) isotropic and (b) anisotropic elliptic annulus with mixed boundary conditions at a frequency $\omega=10$\,s$^{-1}$ and rigidity scaling $D=5$\,Pa\,m$^{3}$. Here, a small portion of the left side of the annulus has been removed and a clamped boundary condition has been applied at the edge in green while the remaining boundary edges are free. The radius of the innermost ellipse is $r_x=0.25$ and $r_y=0.125$ and the radius of the outermost ellipse is $r_x=0.5$ and $r_y=0.25$.}}
    \label{annulus mixed}
\end{figure}

\begin{figure}
    \captionsetup[subfigure]{margin={1cm, 0cm}}
    \centering
    \begin{subfigure}{0.49\textwidth}
        \centering
        \caption{}
        \label{multiscat_clamped}
        \includegraphics[width=\linewidth]{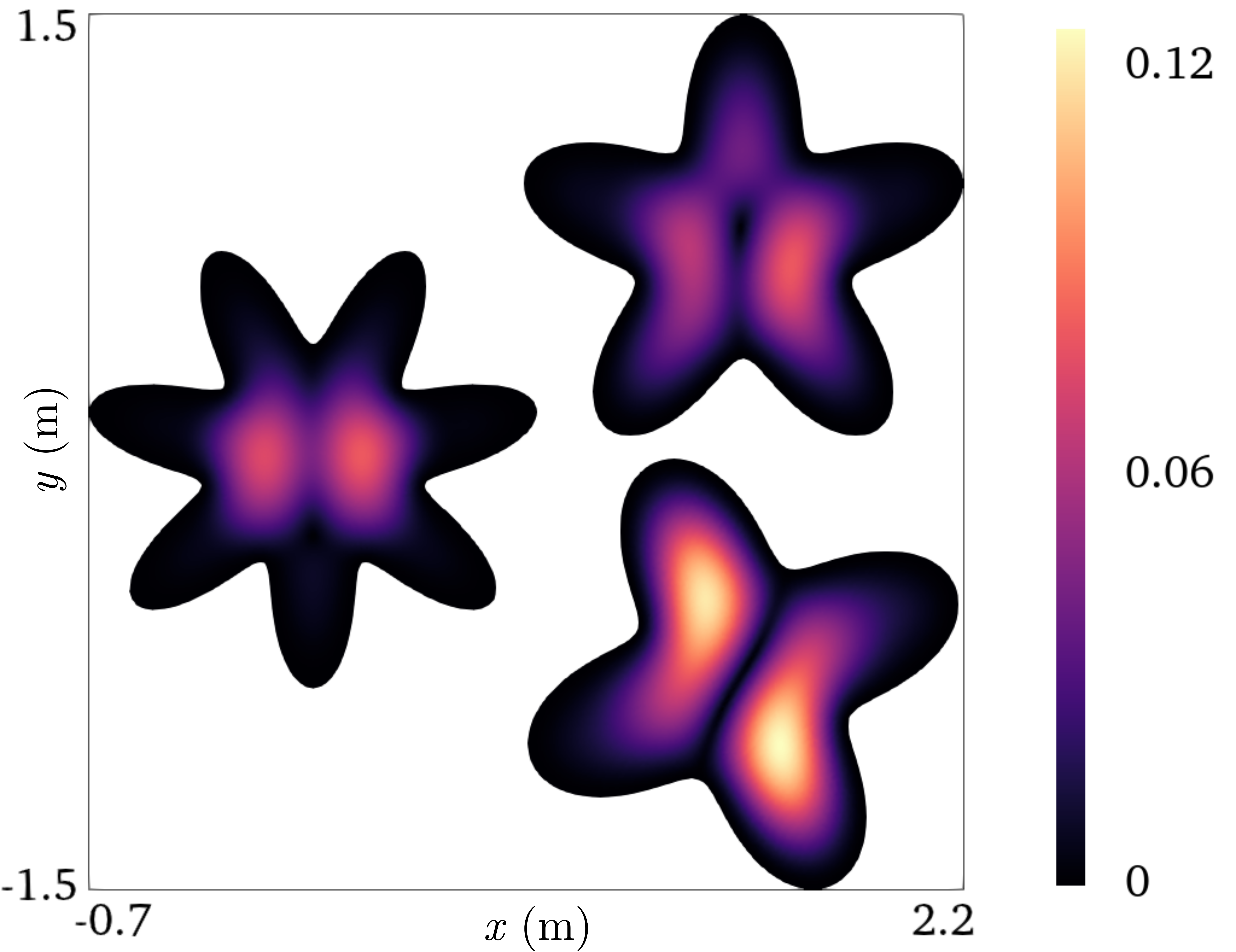}
    \end{subfigure}
    \begin{subfigure}{0.49\textwidth}
        \centering
        \caption{}
        \label{multiscat_free}
        \includegraphics[width=\linewidth]{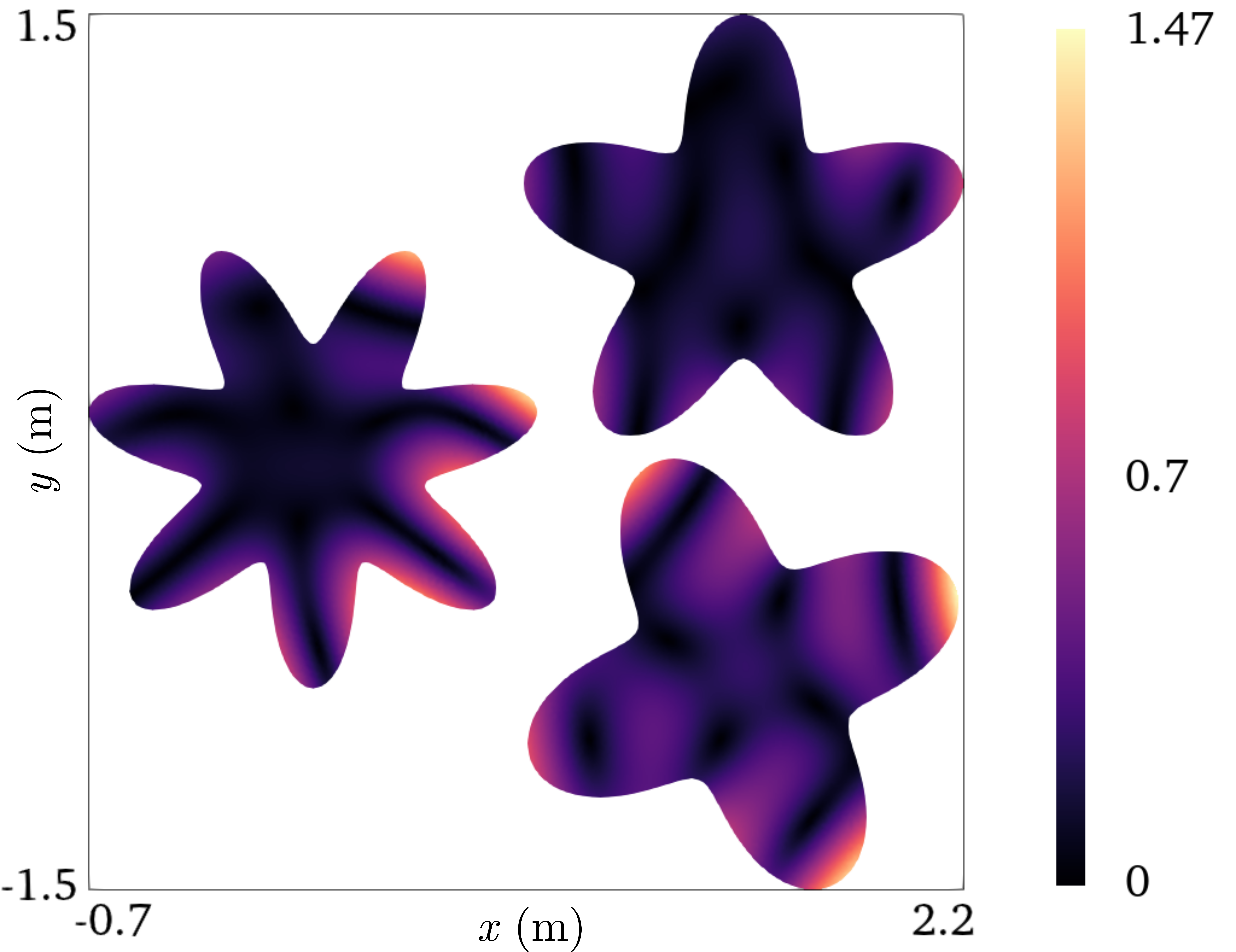}
    \end{subfigure}
    \caption{\change{Nondimensionalised vertical plate displacements $\w(x,y)/A$ for the case of multiple scattering isotropic plates with (a) clamped and (b) free boundary conditions at a frequency $\omega=10$\,s$^{-1}$ and rigidity scaling $D=5$\,Pa\,m$^{3}$. The boundaries of the geometries are parametrised by $x_i(t)=x_i+r(t;k_i)\cos(t)$, $y_i(t)=y_i+r(t;k_i)\sin(t)$ for $t\in[0,2\pi)$ where $r(t;k_i)=0.6+0.2\sin(k_it)$, $x_i=(0,1.5,1.5)$, $y_i=(0,0.75,-0.75)$, and $k_i=(7,5,4)$.}}
    \label{multiscat isotropic}
\end{figure}

\change{The finite element method described in Section~\ref{sec: arb shape} readily allows for mixed boundary conditions on $\partial\Gamma$ as well as arbitrarily-shaped plates. We consider the case of mixed boundary conditions in the results in Figure~\ref{mixed bcs}. Here, the left edge of the rectangular plate is clamped while the remaining edges are free. Figure~\ref{disk isotropic} shows an example of an isotropic disc with clamped and free boundary conditions. Our method readily extends to more complicated plate geometries combined with mixed boundary conditions; Figure~\ref{annulus mixed} shows an example of an elliptic annulus with mixed boundary conditions. Finally, the method also readily handles multiple scattering of arbitrarily-shaped plates. In this case, the dry modes are computed over the entire mesh, which  comprises of disconnected regions. Thus, the method is identical to the previous cases. Figure~\ref{multiscat isotropic} shows the results for multiple scattering isotropic plates.}

\change{To conclude, this paper has introduced a boundary integral equation/constant panel method to solve the problem of linear water waves by submerged elastic plates. The method applies for arbitrary anisotropy provided the rigidity coefficients $D_{ijkl}$ do not vary across the plate. The method can be extended to non-constant rigidity coefficients, angled plates or to shells, but each of these increases the mathematical and computational complexity. As the goals of this paper were primarily methodological, the numerical results provided have sought to (i) provide benchmark calculations of standard cases to facilitate further investigations of this topic (e.g., square plates with uniform boundary conditions, Figs \ref{fig:scs_isotropic}--\ref{fig:anisotropic_displacement_ff_F}), and (ii) to provide a selection of results for arbitrary shaped plates and plates with non-uniform boundary conditions to showcase the capabilities of the method (e.g., Figures \ref{mixed bcs}--\ref{multiscat isotropic}). Future work could adapt this method to study submerged piezoelectric bimorph plate wave energy converters, as was done by \citet{renzi2016hydroelectromechanical} in the case of transversely invariant fluid/plate motions in one horizontal dimension \citep[see also][]{WEGERT2026124792,MURARI2026126647}.}

\begin{table}
\centering
\begin{tabular}{lrrrrrr}
            & $\tilde{D}_{11\change{11}}$ & $\tilde{D}_{22\change{22}}$ & $\tilde{D}_{1\change{1}2\change{2}}$ & $\tilde{D}_{1\change{1}\change{12}}$ & $\tilde{D}_{\change{2}2\change{12}}$ & $\tilde{D}_{\change{12}\change{12}}$ \\\hline
Isotropic   & 1                & 1                & 0.3              & 0                & 0                & 0.35             \\\hline
Anisotropic & 1                & 1                & 0.9082           & 0.6724           & 0.6724           & 0.9341          
\end{tabular}
\caption{Unscaled rigidity coeffficients used to generate the results in this paper. The Poisson's ratio associated with the isotropic plate rigidity coefficients is $0.3$. The coefficients for the anisotropic plate are equivalent to those in \cite{10.1115/1.4053090} for the case $D=1$\,Pa\,m$^{3}$. All values are non-dimensional}
\label{tab:rigidity_coeffs}
\end{table}

\acknowledgements

\subsection*{Funding}
This study was supported by the Australian Research Council's Discovery Projects funding scheme (DP240102104).

\subsection*{Declaration of Interests}
The authors report no conflict of interest.

\subsection*{Data availability}
Data sharing does not apply to this article, as no new data was created or analysed in this study. The source code and scripts for this work is available at \url{https://github.com/zjwegert/SemiAnalyticWECs.jl}. 

\bibliographystyle{jfm}
\bibliography{bibfile}

\end{document}